\documentclass[aps,prx,twocolumn,nofootinbib,superscriptaddress,10pt,noeprint]{revtex4-2}
\usepackage{amsmath,amsthm,amsfonts,amssymb,amscd,bbold,bm}
\usepackage[T1]{fontenc}
\DeclareUnicodeCharacter{2212}{\textminus}
\usepackage{dcolumn}
\usepackage{physics}
\usepackage{graphicx}
\usepackage{epstopdf}
\usepackage{pgf}
\usepackage{tabularx}
\usepackage{subfigure}
\usepackage[normalem]{ulem}
\definecolor{ManuscriptSection}{HTML}{B74B45}
\definecolor{ManuscriptLink}{HTML}{1A5FB4}
\usepackage[colorlinks,allcolors=ManuscriptLink]{hyperref}

\makeatletter
\newcommand{\manualauthormarks}{%
  \def\@affil@present@script{\aftergroup\false@sw}%
  \let\frontmatter@footnotemark\@gobble
}
\makeatother
\begin{document}

\title{Nonlinear Quantum Transport in a Ge/SiGe Two-Dimensional Hole Gas}

\author{\href{https://orcid.org/0009-0008-7297-6332}{Yulei Zhang}}
\thanks{These authors contributed equally to this work.}
\affiliation{Beijing Academy of Quantum Information Sciences, Beijing 100193, China}
\affiliation{Center for Carbon-based Electronics and Key Laboratory for the Physics and Chemistry of Nanodevices, School of Electronics, Peking University, Beijing 100871, China}

\author{\href{https://orcid.org/0009-0009-0794-6310}{Zhanning Wang}}
\thanks{These authors contributed equally to this work.}
\affiliation{Instituto de Ciencia de Materiales de Madrid (ICMM)-Consejo Superior de Investigaciones Cient\'{i}ficas (CSIC), 28049 Madrid, Spain}

\author{\manualauthormarks\href{https://orcid.org/0000-0001-9826-2786}{Jiankun Li,\textsuperscript{1,*,\textdagger}}}
\thanks{To whom all correspondence should be addressed: Jiankun Li}
\affiliation{Beijing Academy of Quantum Information Sciences, Beijing 100193, China}

\author{\href{https://orcid.org/0000-0001-8563-5424}{Zhenzhen Kong}}
\thanks{These authors contributed equally to this work.}
\affiliation{Beijing Superstring Academy of Memory Technology, Beijing 100176, China}
\affiliation{Hefei National Laboratory, Hefei 230088, China}

\author{\href{https://orcid.org/0000-0001-6896-1631}{Hongzhang Wang}}
\affiliation{Beijing Academy of Quantum Information Sciences, Beijing 100193, China}

\author{\href{https://orcid.org/0009-0001-2395-5729}{Wendong Bian}}
\affiliation{Beijing Academy of Quantum Information Sciences, Beijing 100193, China}

\author{\href{https://orcid.org/0009-0006-4649-4757}{Tianming Chang}}
\affiliation{Center for Carbon-based Electronics and Key Laboratory for the Physics and Chemistry of Nanodevices, School of Electronics, Peking University, Beijing 100871, China}

\author{\href{https://orcid.org/0000-0002-0347-5883}{Zhengshan Guo}}
\affiliation{Beijing Academy of Quantum Information Sciences, Beijing 100193, China}

\author{\href{https://orcid.org/0000-0002-8171-3189}{Yongfeng Wang}}
\thanks{To whom all correspondence should be addressed: Yongfeng Wang}
\affiliation{Center for Carbon-based Electronics and Key Laboratory for the Physics and Chemistry of Nanodevices, School of Electronics, Peking University, Beijing 100871, China}

\author{\href{https://orcid.org/0000-0002-1311-8863}{Guilei Wang}}
\thanks{To whom all correspondence should be addressed: Guilei Wang}
\affiliation{Beijing Superstring Academy of Memory Technology, Beijing 100176, China}
\affiliation{Hefei National Laboratory, Hefei 230088, China}

\author{\href{https://orcid.org/0000-0001-9083-9835}{Tian Pei}}
\thanks{To whom all correspondence should be addressed: Tian Pei}
\affiliation{Beijing Academy of Quantum Information Sciences, Beijing 100193, China}

\date{\today}
\begin{abstract}
Nonlinear transport provides a means of probing physics inaccessible within linear transport.
Here, we report both longitudinal and transverse second-order transport in a Ge/SiGe two-dimensional hole gas without an applied in-plane magnetic field.
Under a perpendicular magnetic field ($B$), Landau-quantization-modulated second-order oscillations emerge.
For transport along the $[100]$ crystallographic direction, the longitudinal signal predominantly obeys even-in-$B$ symmetry and the transverse signal follows odd-in-$B$ symmetry, whereas an enhanced odd longitudinal component develops along the $[110]$-oriented channel.
In the low-field range, the nonlinear oscillations exhibit an approximately $\pi/2$ phase shift relative to the linear Shubnikov-de Haas oscillations.
Scaling analysis identifies long-range small-angle scattering from remote charged disorder as the dominant finite-field mechanism.
A single-mirror model combining Rashba spin mixing and directional symmetry breaking accounts for the key observations.
Rotation of the nonlinear conductivity tensor further explains the parity crossover observed for the $[110]$ crystal direction.
These results advance the understanding of nonlinear quantum transport in hole systems and provide a route toward second-order spintronic device design.
\end{abstract}
\maketitle

\section{Introduction}
\label{Sec1_introduction}

Realistic semiconductor quantum devices are shaped by disorder, interface asymmetry, strain, and electrostatic inhomogeneity, which can do more than limit carrier mobility~\cite{Scappucci2021a,Du2021a}.
They can also modify the effective symmetry and spin-orbit interaction (SOI) of low-dimensional electronic states~\cite{Manchon2015a,Kang2024a,Gholizadeh2023}.
Linear transport provides powerful information on carrier density, mobility, and scattering~\cite{Laroche2016a,Guo2026a} and can constrain SOI through magnetotransport.

Developing transport probes that are directly sensitive to these hidden degrees of freedom is therefore important both for understanding SOI quantum transports~\cite{Dantas2023a} and for identifying physical mechanisms of quantum devices~\cite{Cullen2021a,Nakazawa2025a,Gong2026a}.
This issue is particularly relevant to Ge hole devices, where SOI enables electrical control of hole spins~\cite{Manchon2015a,Watzinger2018a}.
Charge disorder~\cite{Connors2019a,Lodari2021a} and interface imperfections~\cite{Martinez2022a,Cifuentes2024a,Rong2025a} can perturb the local electrostatic potential.
Variations in strain and confinement can modify SOI and the effective $g$ tensor~\cite{Abadillo-Uriel2023a,Massai2024a,Hendrickx2024a,RodriguezMena2023a}, contributing to variability among hole-spin qubit devices~\cite{Saez-Mollejo2025a,Zhang2025a,John2025a,Martinez2026a}.

Nonlinear phenomena, which break the simple proportionality between stimulus and signal, offer this additional sensitivity~\cite{Wang2023a,Wang2025a,He2026a,Xiao2025a,Lai2021a,Jiang2026a,Bhalla2021a}.
Pioneering theoretical and experimental studies of nonlinear Hall transport show that second-order currents can carry signatures of the quantum metric and Berry curvature, with spatial symmetry constraining the allowed responses~\cite{Ma2019a,Kang2019a,Bhalla2022a,Huang2023a,Gao2023a,Krzyzewska2024a,Zhong2026a,Wang2021a}.
Temperature-dependent investigations further revealed the effectiveness of nonlinear response: it distinguishes intrinsic and extrinsic origins~\cite{Duan2022a} and resolves disorder-related contributions~\cite{Lu2024a}.
Nonlinear quantum oscillations can probe Fermi-surface geometry, and their phase and beating patterns can help distinguish spin textures within spin-orbit-coupled transport models~\cite{Kar2024a,Nakazawa2026a,Xiao2023a}.
In prior studies, nonreciprocal transport in gated two-dimensional electron gases demonstrated the sensitivity of nonlinear signals to magnetic field and contact configuration~\cite{Iwakiri2023a}.
Nonlinear quantum oscillations have also been observed in a topological Dirac semimetal~\cite{Kalappattil2026a}.
Calculations for a Ge two-dimensional hole gas (2DHG) with an applied in-plane magnetic field predict that nonlinear Shubnikov-de Haas (SdH) oscillations depend on the spin texture~\cite{Nakazawa2026a}.
Here, we ask how device-induced symmetry breaking shapes the nonlinear response in Ge/SiGe heterostructures.

In this article, inspired by remarkable advances in nonlinear transport, we investigate how a nonlinear response emerges in a SOI semiconductor without an applied in-plane magnetic field, which is commonly used to break time-reversal symmetry (TRS) and modify the spin texture~\cite{Cullen2021a,Lesne2023a}.
Focusing on a prototypical group-IV semiconductor quantum platform, Ge/SiGe 2DHG, we present the experimental observation of nonlinear quantum oscillations in both longitudinal and transverse components under perpendicular magnetic field.
Along the $[100]$ crystallographic direction, the second-order voltages predominantly retain the magnetic-field parities of their linear counterparts and exhibit an approximately $\pi/2$ phase shift relative to the linear SdH oscillations over selected low-field intervals.
A magnetic-field-driven parity crossover is observed in $[110]$-oriented samples.
To investigate the origins of the second-order signals, we carry out scaling law and symmetry analyses.
Skew scattering, symmetry breaking and Rashba SOI (RSOI) collectively give rise to the observed second-order nonlinear transport.

\section{Results}
\label{Sec2_results}

\subsection{Measurement setup}
\label{Sec2p1_measurement}

The Ge/SiGe heterostructure in this study is grown along the $[001]$ direction, defined as $z$, and consists of an 11 nm-thick Ge quantum well sandwiched between a 34 nm-thick top $\mathrm{Si}_{0.2}\mathrm{Ge}_{0.8}$ barrier and a 350 nm-thick bottom $\mathrm{Si}_{0.2}\mathrm{Ge}_{0.8}$ buffer layer.
This sandwich structure is grown on a thick relaxed $\mathrm{Si}_{1-x}\mathrm{Ge}_x$ buffer layer with $x$ varying from 0 to 0.8.
The buffer imposes biaxial compressive strain on the embedded Ge quantum well.
Compressive strain and quantum confinement split the heavy-hole and light-hole subbands, yielding a heavy-hole-dominated lowest subband.
Structural inversion asymmetry gives rise to Rashba spin-orbit terms in the effective Hamiltonian of this subband~\cite{Hendrickx2018a,Mizokuchi2018a,Terrazos2021a}.
Via band structure engineering, quantum confinement enables the formation of a high-quality 2DHG at the interface between the top $\mathrm{Si}_{0.2}\mathrm{Ge}_{0.8}$ barrier and Ge well layer.
The heterointerfaces are carefully optimized to suppress atomic interdiffusion and interfacial roughness, both of which are known sources of spatial inhomogeneity in SOI, $g$ tensor parameters and disorder for quantum devices.
Hall bar devices along $[100]$ and $[110]$ crystallographic directions are fabricated using standard microfabrication techniques (see Supplemental Material~\cite{Supplemental}, Sec. S1, for more film growth and device fabrication details).
We use a fixed crystallographic basis with $x\parallel[100]$, $y\parallel[010]$, and $z\parallel[001]$.
For the $[110]$ Hall bar, the channel and in-plane transverse axes are $x'\parallel[110]$ and $y'\parallel[\bar{1}10]$, respectively, with the same $z$ axis.

\begin{figure*}[t]
\centering
\includegraphics[width=\textwidth]{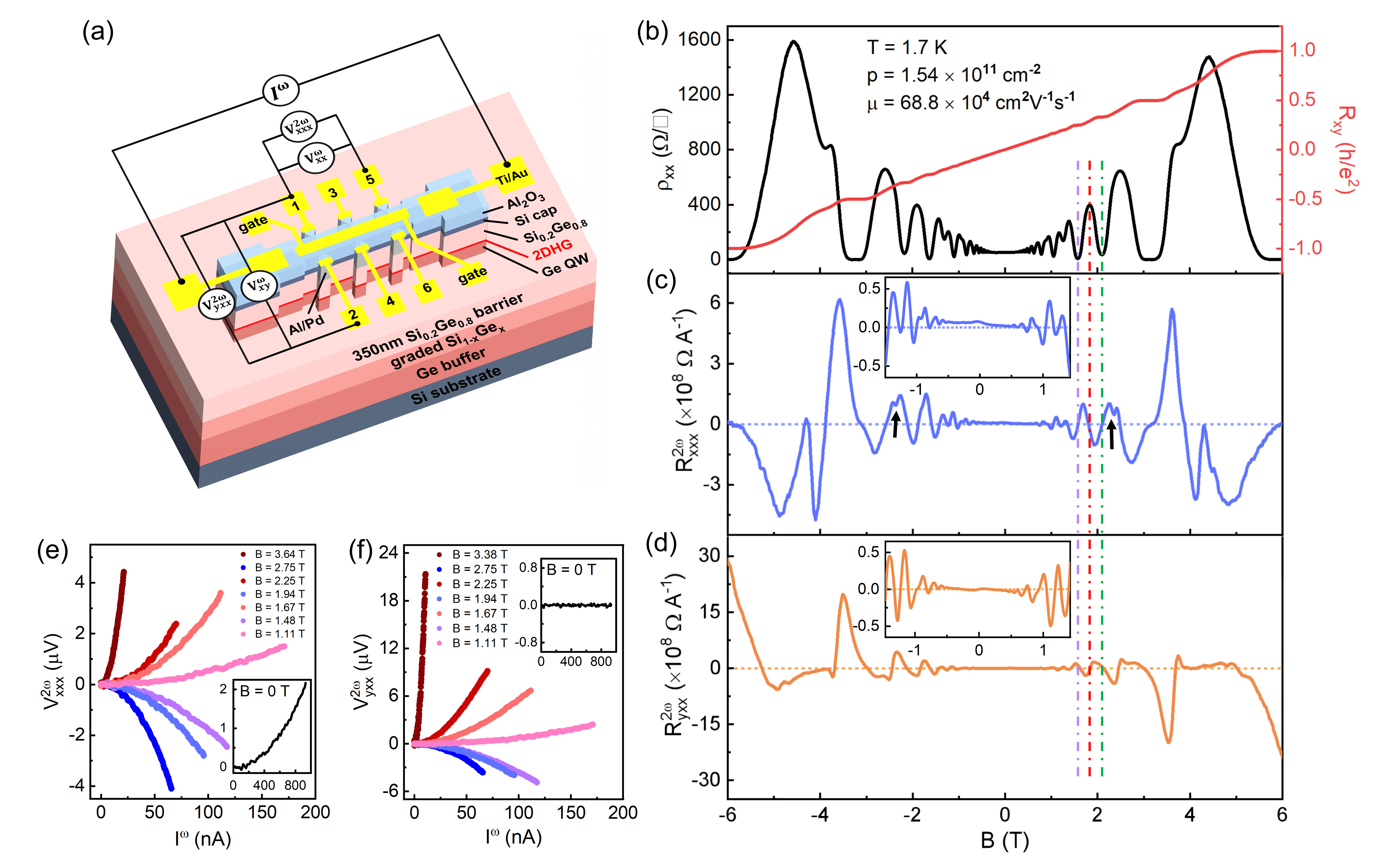}
\caption{Linear and nonlinear magnetotransport in Ge/SiGe 2DHG.
(a) Device configuration and measurement setup of the Hall bar devices.
A fundamental-frequency ac current is applied along the Hall bar channel, and the linear and nonlinear signals are measured simultaneously.
(b) Linear longitudinal resistivity $\rho_{xx}$ (black) and normalized transverse resistance $R_{xy}$ (red) plotted against the out-of-plane magnetic field $B$.
(c, d) Magnetic-field dependence of second-order quantum oscillations in both longitudinal (c) and transverse (d) directions.
The insets in (c--d) are magnified views of the low-field region, respectively.
Vertical dashed lines mark a $90^\circ$ phase shift between linear and nonlinear signals.
(e--f) Parabolic nonlinear $V_{xxx}^{2\omega}$ (e) and $V_{yxx}^{2\omega}$ (f) as a function of excitation current $I^\omega$ at fixed $B$.
The insets in (e) and (f) demonstrate the presence of $V_{xxx}^{2\omega}$ and absence of $V_{yxx}^{2\omega}$ at $B = 0\ \mathrm{T}$, respectively.}
\label{fig:1}
\end{figure*}

All Hall bars adopt identical channel width and aspect ratio to rule out geometric artifacts when comparing transport signals between different crystallographic axes.
With $x$-direction AC harmonic voltage measurements at a fixed excitation frequency of 17.77 Hz, the linear and nonlinear quantum transports are explored simultaneously to eliminate systematic errors originating from device drift, magnetic field hysteresis or time-dependent sample variations.
We respectively mark the longitudinal and transverse second-order resistances (voltages) as $R_{xxx}^{2\omega}$ ($V_{xxx}^{2\omega}$) and $R_{yxx}^{2\omega}$ ($V_{yxx}^{2\omega}$), where the first index specifies the voltage-detection direction and the last two indices denote the driving electric field directions.
A metallic top gate separated by a dielectric layer is integrated on the Hall bars to alter the sheet hole density $p$ (and hence mobility $\mu$), enabling us to explore the evolution of transport across a wide density window.
The sketch of the device structure and measurement setup is illustrated in Fig.~\ref{fig:1}(a).

\subsection{Characteristics of the nonlinear response along \texorpdfstring{$[100]$}{[100]} crystallographic direction}
\label{Sec2p2_response100}

We begin our analysis with the Hall bar devices along the $[100]$ crystallographic direction.
Maintaining a constant gate voltage $V_{\text{g}}$, the linear magnetotransport characteristics are carried out at a base temperature of $T = 1.7\ \mathrm{K}$.
As presented in Fig.~\ref{fig:1}(b), the longitudinal resistivity $\rho_{xx}$ exhibits pronounced SdH oscillations originating from the formation of discrete Landau levels under an out-of-plane magnetic field $B$.
Meanwhile, the normalized Hall resistance $R_{xy}$ exhibits plateaus with magnitudes close to $1/\nu$ at filling factors $\nu$~\cite{Yan2023a}.
The sheet hole density $p=1.54\times10^{11}\ \mathrm{cm}^{-2}$ and mobility $\mu=68.8\times10^4\ \mathrm{cm}^2/(\mathrm{V}\,\mathrm{s})$ are extracted.
The large Dingle ratio ($\tau_{\text{t}}/\tau_{\text{q}}=48.1$, where $\tau_{\text{t}}$ and $\tau_{\text{q}}$ are the transport and quantum lifetimes, respectively) together with the mobility-density scaling ($\mu\propto p^\alpha$ with $\alpha=1.52$) reveals that small-angle scattering induced by remote charged impurities constitutes the dominant transport mechanism~\cite{DasSarma2013a,Su2017a,Stehouwer2023a,Myronov2025a}.
Further details of the fitting procedure for the mobility-density power law, Dingle ratio extraction, and extended discussion of scattering mechanisms are provided in Supplemental Material~S2.

Figures~\ref{fig:1}(c--d) respectively demonstrate the longitudinal and transverse second-order magnetotransport signals, which are acquired simultaneously with the first-order data in Fig.~\ref{fig:1}(b) to ensure that their magnetic-field evolution is compared under identical experimental conditions.
Both $R_{xxx}^{2\omega}$ and $R_{yxx}^{2\omega}$ display well-resolved oscillatory features with alternating signs.
Under magnetic-field reversal, $R_{xxx}^{2\omega}(B)$ is predominantly even, like $\rho_{xx}$, and $R_{yxx}^{2\omega}(B)$ is predominantly odd, like the Hall response $R_{xy}$.

An intriguing observation is a fractional state at filling factor $\nu=8/3$, marked by the black arrows in Fig.~\ref{fig:1}(c).
This feature appears in the second-order SdH oscillations while leaving no discernible signature in either $\rho_{xx}$ or $R_{xy}$.
In Ge/SiGe 2DHG systems, SOI and Landau-level mixing can modify the effective interactions between holes and thereby affect the relative sizes of the fractional quantum Hall gaps~\cite{Huang2019a}.
Combined with extrinsic factors such as temperature and disorder, the dip at $\nu=8/3$ is too faint to be resolved in linear $\rho_{xx}$.
The second-order response acts as an energy-differential probe of states in the Fermi level, rather than a direct measure of the density of states (DOS).
$R_{xxx}^{2\omega}$ carries additional sensitivity to the geometric contour and spin texture of the Fermi surface, enabling the resolution of fragile gaps obscured in linear transport.

The second-order voltage follows the expected quadratic scaling with excitation current.
Figures~\ref{fig:1}(e--f) demonstrate the measured relations between the second-order voltages and the injected current $I^\omega$ of $[100]$ oriented Hall bar devices at fixed magnetic fields.
Robust quadratic responses of both $V_{xxx}^{2\omega}$ and $V_{yxx}^{2\omega}$ versus $I^\omega$ are observed across the full magnetic-field window investigated.

\begin{figure*}[t]
\centering
\includegraphics[width=\textwidth]{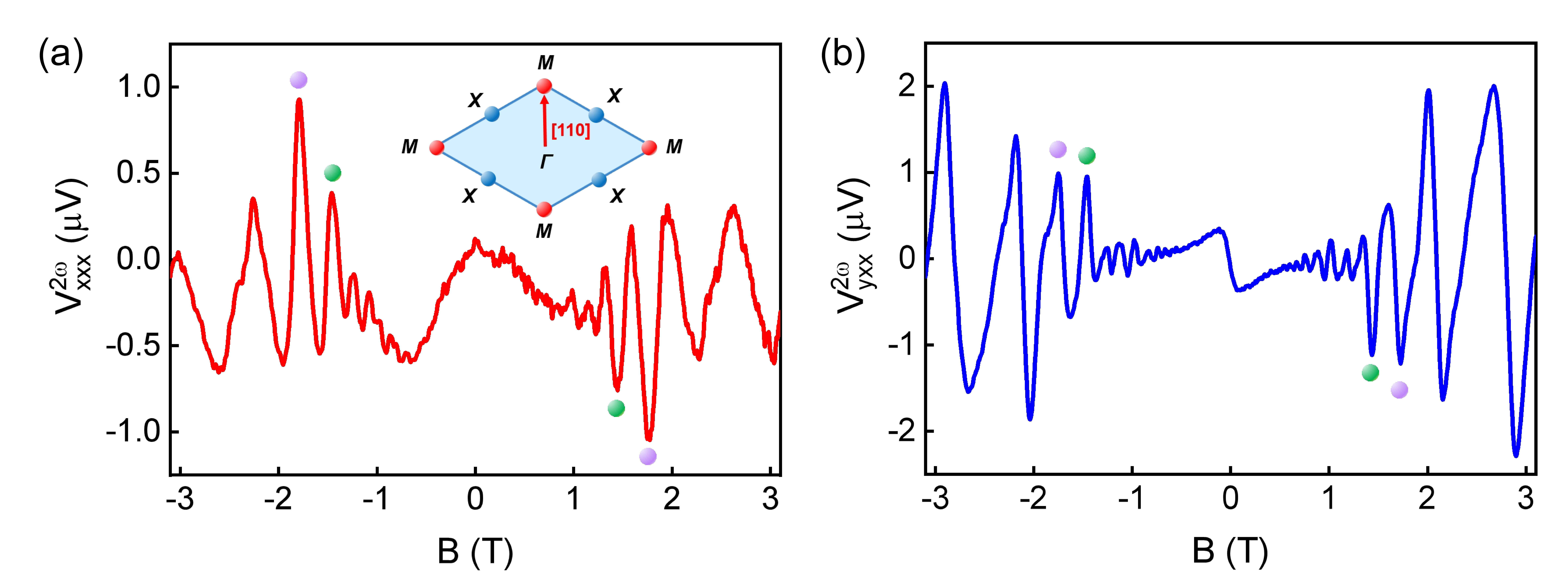}
\caption{Second-order voltages for the $[110]$-aligned Hall bar.
(a) Longitudinal voltage $V_{xxx}^{2\omega}$ and (b) transverse voltage $V_{yxx}^{2\omega}$ versus perpendicular magnetic field.
$V_{xxx}^{2\omega}$ is even dominated at small $B$ and transitions toward odd parity once quantum oscillations emerge, while $V_{yxx}^{2\omega}$ remains odd symmetry over the full measured field range.
Purple and green dots mark selected pairs of extrema at positive and negative fields.
The inset in panel (a) shows a schematic Brillouin zone with an arrow from the zone center $\Gamma$ along the $[110]$ direction.}
\label{fig:2}
\end{figure*}
For $B = 0\ \mathrm{T}$, $V_{xxx}^{2\omega}$ still follows a quadratic scaling with $I^\omega$, though the magnitude is suppressed compared with the finite-field case.
The measured transverse voltage $V_{yxx}^{2\omega}$ remains close to zero over the accessible current range.
This is consistent with the single-mirror model, which predicts a transverse second-order response that is odd in $B$ and vanishes at zero field.

To test whether the observed second-order signals arise from nonlinear transport in the sample rather than from capacitive pickup or contact-induced nonlinearities such as rectification, we performed a series of control measurements such as quadratic current scaling, probe configuration reversal, Ohmic contact measurements, and the absence of frequency dependence (Supplemental Material~S3 and~S4).

\subsection{Nonlinear quantum oscillation along \texorpdfstring{$[110]$}{[110]} crystallographic direction}
\label{Sec2p3_oscillation110}

The crystallographic dependence provides a further distinction between the linear and nonlinear transport signals.
The full set of second-order traces for the $[110]$-oriented device is presented in Fig.~\ref{fig:2}.
$V_{xxx}^{2\omega}$ shows a magnetic-field driven parity crossover.
At low magnetic fields, before quantum oscillations appear, the signal is dominated by an even component under magnetic-field reversal, consistent with the parity behavior we observed for the $[100]$ Hall bar in the same low-field regime.
As $B$ increases and Landau quantization sets in, pronounced quantum oscillations of $V_{xxx}^{2\omega}$ gradually develop, and the odd component grows to dominate.
In contrast, $V_{yxx}^{2\omega}$ remains odd over the measured magnetic-field range, retaining the same parity characteristic as that in the $[100]$ Hall bar device [Fig.~\ref{fig:2}(b)].
This contrast between the two second-order channels highlights a key anisotropic feature unique to the nonlinear transport regime.
Linear SdH oscillations and quantized Hall plateaus, by comparison, do not exhibit any type of field-induced parity transition that is sensitive to the crystal orientation.

The measurements along the $[100]$ and $[110]$ Hall bars suggest that the nonlinear response depends on the crystallographic direction.
While Landau quantization contributes to the second-order response, the in-plane symmetry of the hole system may also influence its parity under magnetic-field reversal.

\section{Discussion}
\label{Sec3_discussion}

\subsection{Scaling-law analysis}
\label{Sec3p1_scaling}

The observed nonlinear oscillations may originate from a rich set of mechanisms, such as quantum metric dipole (QMD)~\cite{Zhu2025a,BurgosAtencia2026a}, Berry curvature dipole (BCD), skew scattering, side-jump scattering, and so on~\cite{Atencia2026a}.
A well-established strategy to separate these contributions is to characterize the scaling dependence of the nonlinear response on the transport scattering time $\tau_{\text{t}}$.
At zero magnetic field, the Drude relation gives $\tau_{\text{t}}=\sigma_{xx}(0)m^*/(pe^2)$.
The analysis is conducted by changing the device temperature to tune $\sigma_{xx}$.
In the quasistatic limit, the second-order nonlinear current density is given by:
\begin{equation}\label{eq:1}
j_{ijk}^{2\omega}=\sum_{j,k=x,y} \chi_{ijk}(B)E_jE_k,
\end{equation}
where $i=x,y$ respectively labels longitudinal and transverse detection, $\chi_{ixx}$ is a second-order nonlinear conductivity tensor and $E_x$ is the first-order longitudinal electric field.
We then convert $j_{ixx}^{2\omega}$ to the second-order electric field through the linear conductivity, following $E_{ixx}^{2\omega}=j_{ixx}^{2\omega}/\sigma_{xx}=\chi_{ixx}E_xE_x/\sigma_{xx}$.
The scaling relation is rewritten as~\cite{Du2019a,He2021a,Huang2025a}:
\begin{equation}\label{eq:2}
\frac{E_{ixx}^{2\omega}}{E_x^2}=\frac{\chi_{ixx}}{\sigma_{xx}}=a_{ixx}\sigma_{xx}^2+b_{ixx}\sigma_{xx}+c_{ixx},
\end{equation}
where $E_{xxx}^{2\omega}=V_{xxx}^{2\omega}/L$, $E_{yxx}^{2\omega}=V_{yxx}^{2\omega}/W$ and $E_x=V_x/L$ can be respectively deduced from the measured voltage drops at frequency $2\omega$ and $\omega$.
$L=200\ \mu\mathrm{m}$ and $W=35\ \mu\mathrm{m}$ correspond to the channel length and width of the Hall bar geometry.
The coefficients $a_{ixx}$, $b_{ixx}$ and $c_{ixx}$ serve to distinguish the underlying mechanisms.
The quadratic coefficient $a_{ixx}$ can include contributions from both Gaussian and non-Gaussian skew scattering.
The linear coefficient $b_{ixx}$ can include contributions from both side-jump and Gaussian skew scattering.
In the zero-field scalar Drude limit, the constant offset term $c_{ixx}$ can include a symmetry-allowed BCD contribution, while a QMD contribution of order $\tau_{\text{t}}^0$ to the nonlinear conductivity scales as $\sigma_{xx}^{-1}$ after normalization.

\subsection{Mechanism of the magnetotransport behavior}
\label{Sec3p2_magnetotransport}

\begin{figure*}[t]
\centering
\includegraphics[width=\textwidth]{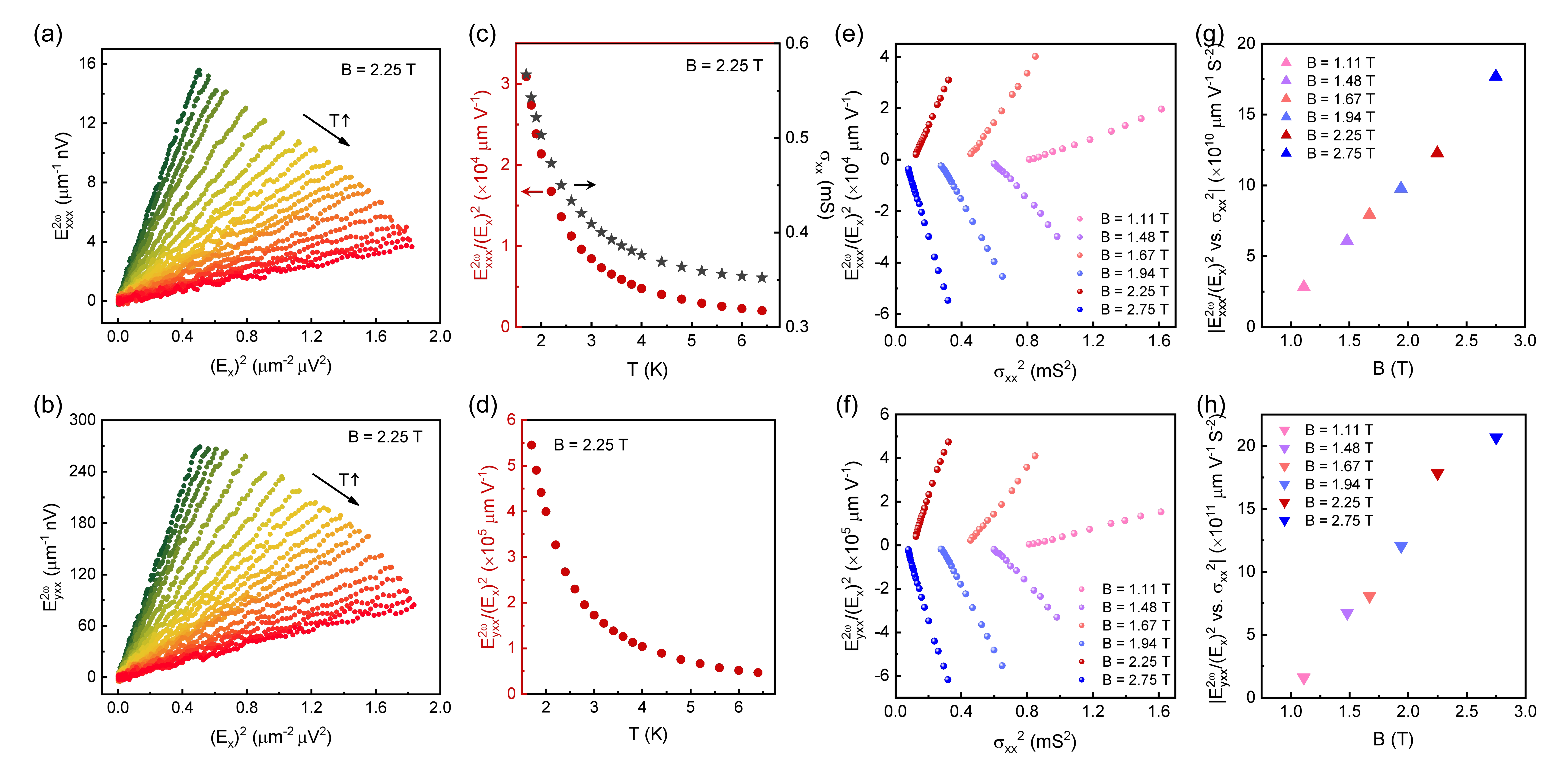}
\caption{Temperature and magnetic-field dependence of the second-order response.
(a, b) The $E_{xxx}^{2\omega}$ (a) and $E_{yxx}^{2\omega}$ (b) depend linearly on $(E_x)^2$ at different temperatures.
(c, d) The temperature dependence of $E_{xxx}^{2\omega}/(E_x)^2$, $\sigma_{xx}$ (c) and $E_{yxx}^{2\omega}/(E_x)^2$ (d).
(e, f) The normalized second-order longitudinal electric field $E_{xxx}^{2\omega}/(E_x)^2$ (e) and transverse electric field $E_{yxx}^{2\omega}/(E_x)^2$ (f) plotted as a function of $\sigma_{xx}^2$ at various magnetic fields.
(g, h) The magnitudes of slopes extracted from panels (e) and (f) versus $B$, which also follow a linear relation with $B$.}
\label{fig:3}
\end{figure*}

\indent Under an out-of-plane magnetic field, the mirror symmetry $M_y$ (mirror reflection with respect to the $x$-$z$ plane) relates the systems at $B$ and $-B$, thereby permitting a transverse second-order response odd in $B$.
We then carry out the scaling-law analysis to characterize the temperature evolution of the longitudinal and transverse second-order signals under $B$.
Figures~\ref{fig:3}(a--b) present representative data at $B = 2.25\ \mathrm{T}$.
Both $E_{xxx}^{2\omega}$ and $E_{yxx}^{2\omega}$ vary linearly with the square of $E_x$ over the entire temperature range, with the slopes decaying upon increasing temperature (scattering) and eventually saturating.
The linear dependence of $E_{xxx}^{2\omega}$ and $E_{yxx}^{2\omega}$ on $E_x^2$ under more magnetic fields is shown in Supplemental Material~S5.
The chosen values of $B$ correspond to the peak and valley positions of the oscillation demonstrated in Figs.~\ref{fig:1}(c--d).
Figures~\ref{fig:3}(c--d) show the monotonic decrease of the second-order coefficient $E_{ixx}^{2\omega}/(E_x)^2$ and the first-order conductivity $\sigma_{xx}$ with increasing temperature.
Further analysis in Figs.~\ref{fig:3}(e--f) shows that $E_{ixx}^{2\omega}/(E_x)^2$ scales linearly with $\sigma_{xx}^2$, which points to dominant axis in Eq.~\eqref{eq:2} and skew scattering as the primary origin.

In the linear transport analysis (Supplemental Material~S2), we have established the presence of remote impurity scattering via two independent criteria.
First, the Dingle ratio of 48.1 indicates small-angle scattering as the dominant process.
The characteristic impurity distance estimated from the Dingle ratio is approximately 35.2 nm, which is comparable to the separation between the Si cap layer and the 2DHG.
Second, the power-law exponent $\alpha=1.52$ in the mobility-density relation $\mu\propto p^\alpha$ matches the feature of remote charged impurity scattering.
Accordingly, the remote charged impurities constitute the scattering centers for the skew scattering.

In our theoretical model, we define the total Hamiltonian as $H_{\text{tot}}=H(B_z)+U_{\text{dis}}(r)$, where $U_{\text{dis}}$ denotes fluctuations of the screened Coulomb potential from remote charged impurities.
The screened long-range Coulomb potential yields spin-dependent scattering amplitudes with chiral geometric phases.
As a result, the transition rate for $+k\to +k'$ no longer mirrors that of $-k\to -k'$, breaking the detailed balance between $+k$ and $-k$ states.
The spin imbalance required for the second-order nonlinear response is hence established.

To rationalize the observed second-order transport, we adopt the minimal phenomenological single-mirror effective Hamiltonian for the heavy-hole Kramers doublet in the Ge/SiGe 2DHG:
\begin{equation}\label{eq:3}
\begin{aligned}
H(B_z) &=\frac{\hbar^2k^2}{2m^*}\mathbb{1}+\alpha_1(\sigma_xk_y-\sigma_yk_x) \\
&+\mathrm{i}\alpha_2(k_+^3\sigma_--k_-^3\sigma_+) \\
&+\mathrm{i}\alpha_3(\{k^2,k_+\}\sigma_--\{k^2,k_-\}\sigma_+) \\
&+\lambda k_y\sigma_z+\frac{g_z\mu_{\text{B}}B_z}{2}\sigma_z.
\end{aligned}
\end{equation}
Here, $\sigma_i$ with $i=x,y,z$ are Pauli matrices acting on the heavy-hole pseudospin, $k_\pm=k_x\pm\mathrm{i}k_y$, and $\sigma_\pm=(\sigma_x\pm\mathrm{i}\sigma_y)/2$.
The braces denote the anticommutator $\{A,B\}=AB+BA$.
The perpendicular magnetic field enters through the kinetic wave vector operators $k_i=-\mathrm{i}\pdv*{x_i}-eA_i/\hbar$, where $A$ is the magnetic vector potential and $q=+e$ is the hole charge.
The coefficient $\alpha_1$ describes linear RSOI, while $\alpha_2$ and $\alpha_3$ characterize cubic RSOIs with distinct angular harmonics.
The final term accounts for the Zeeman splitting, with $g_z$ denoting the effective out-of-plane $g$ factor and $\mu_{\text{B}}$ the Bohr magneton.
The Hamiltonian $H(B_z)$ consists of four groups of terms: (i), the kinetic energy term $\frac{\hbar^2k^2}{2m^*}\mathbb{1}$, (ii) the RSOI terms with coefficients $\alpha_1$, $\alpha_2$, and $\alpha_3$, (iii), the directional symmetry-breaking term $\lambda k_y\sigma_z$, (iv) the Zeeman term $\frac{g_z\mu_{\text{B}}B_z}{2}\sigma_z$.
Key theoretical parameters are shown in Table~\ref{tab:params} and the complete calculation process is provided in Supplemental Material~S6--S7.

\begin{table}[t]
\centering
\caption{Experimental and effective-model parameters.}
\label{tab:params}
\begin{tabular}{lll}
\hline
Physical quantity & Symbol & Value \\
\hline
Linear RSOI & $\alpha_1$, $\lambda$ & 1.5, 1 (meV\,nm) \\
Cubic RSOI & $\alpha_2$, $\alpha_3$ & 190, 24 (meV\,nm$^3$) \\
Lifetime & $\tau_{\text{q}}$, $\tau_{\text{t}}$ & 0.53, 25.5 (ps) \\
Well and barrier width & $t_{\text{QW}}$, $t_{\text{b}}$ & 11, 34 (nm) \\
\hline
\end{tabular}
\end{table}

We now elaborate on the origin of the directional symmetry-breaking term $\lambda k_y\sigma_z$.
Isotropic disorder alone is not sufficient to produce an observable second-order signal.
Under ideal symmetry, many second-order conductivity components are forbidden.
For $[100]$-oriented Hall bars, $E_{xxx}^{2\omega}$ ($E_{yxx}^{2\omega}$) behaves as an even (odd) function of $B$.
The mirror $M_y$ reverses the transverse current and leaves the longitudinal current invariant, which gives $\chi_{xxx}(B)=\chi_{xxx}(-B)$ and $\chi_{yxx}(B)=-\chi_{yxx}(-B)$.
The corresponding nonlinear resistivities under current bias have the same field parities.
The twofold rotation $C_{2z}$ about the $z$ axis, obtained by combining the vertical mirrors $M_x$ and $M_y$, forbids all local second-order conductivity components $\chi_{ijk}$ with $i,j,k\in{x,y}$ even in a perpendicular magnetic field.
We model the device electrostatic environment by a static directional asymmetry that breaks $M_x$ while preserving $M_y$ at zero magnetic field.
This static symmetry breaking is represented by $\lambda k_y\sigma_z$ in the heavy-hole Hamiltonian, where $\lambda$ parametrizes the coupling to the directional component of the mean electrostatic potential, $k_y$ is the transverse wave vector, and $\sigma_z$ acts on the heavy-hole pseudospin~\cite{Miserev2017a,Abadillo-Uriel2023a,RodriguezMena2023a,Martinez2026a}.
More analytical details are provided in Supplemental Material~S8.
The $\lambda k_y\sigma_z$ term is an intrinsic in-plane directional asymmetry arising from strain gradients and static lateral potential gradients, which acts as a $z$-directed pseudospin field coupling the transverse momentum to the out-of-plane spin component.
By locking the pseudospin orientation to $k_y$, an out-of-plane spin polarization (a $z$-oriented spin texture) is generated.
Physically, $\lambda k_y\sigma_z$ is equivalent to a $z$-directed pseudospin field that reverses sign with the transverse wave vector $k_y$: carriers at $+k_y$ and $-k_y$ experience opposite effective fields, producing a spin-dependent asymmetry of the transition rates during scattering.
For the experimentalist, $\lambda$ can be regarded as a ``directional bias'' written into the device by its electrostatic and strain environment.
This can also explain why the second-order signal is sensitive to device and crystallographic orientation while linear SdH oscillations and quantized Hall plateaus are not.

While skew scattering and the directional symmetry-breaking term break the $+k/-k$ spin balance, this asymmetry initially exists only in the spin degree of freedom and is inaccessible to direct electrical measurement.
A transducer is required.
The RSOI terms originate intrinsically from band-structure inversion asymmetry, with spin orientation locked to momentum, naturally providing a spin ruler bound to momentum.
Once skew scattering and the $\lambda k_y\sigma_z$ term break the $+k/-k$ spin balance, RSOI maps the disparate spin populations onto the charge transport channel.
At the Fermi surface, RSOI lifts the perfect cancellation between the $+k$-derived forward velocity and the $-k$-derived backward velocity due to spin imbalance, giving rise to detectable second-order nonlinear voltages.

It is worth emphasizing that skew-scattering, $\lambda k_y\sigma_z$ term and RSOI are all indispensable because each supplies a necessary element.
Skew scattering from remote impurity breaks the balance between $+k$ and $-k$.
The $\lambda k_y\sigma_z$ term breaks $M_x$ symmetry and lifts spins out of the plane, and RSOI serves as the spin-to-charge converter.
Interestingly, if we plot the absolute value of slopes extracted from Figs.~\ref{fig:3}(e--f) as a function of $B$, the resulting curves are nearly straight lines [Figs.~\ref{fig:3}(g--h)].
As $b_{ixx}$ and $c_{ixx}$ in Eq.~\eqref{eq:2} are nearly zero, Figs.~\ref{fig:3}(g--h) essentially display the magnetic-field dependence of $a_{ixx}$ at longitudinal [$a_{xxx}$, Fig.~\ref{fig:3}(g)] and transverse direction [$a_{yxx}$, Fig.~\ref{fig:3}(h)], respectively.
Coefficient $a_{ixx}$, with the transport weights from conductivity (carrier density, mobility, and relaxation) factored out, denotes the second-order nonlinear strength and is governed by symmetry breaking, Rashba SOI, and the Zeeman effect.
In our minimal effective Hamiltonian, neither the symmetry-breaking term $\lambda k_y\sigma_z$ nor the Rashba terms is affected by the magnetic field.
As $B$ increases, the Zeeman energy $(1/2)g_z\mu_{\text{B}}B_z\sigma_z$ splits the two pseudospin subbands.
This degeneracy lifting breaks the balance between the two spin branches, and suppresses their mutual cancellation.
The net strength of the effective spin-momentum asymmetry set by $\lambda k_y\sigma_z$ therefore grows linearly with the Zeeman splitting energy, which explains the observed linear increase of the nonlinear response with $B$.

\begin{figure*}[t]
\centering
\includegraphics[width=\textwidth]{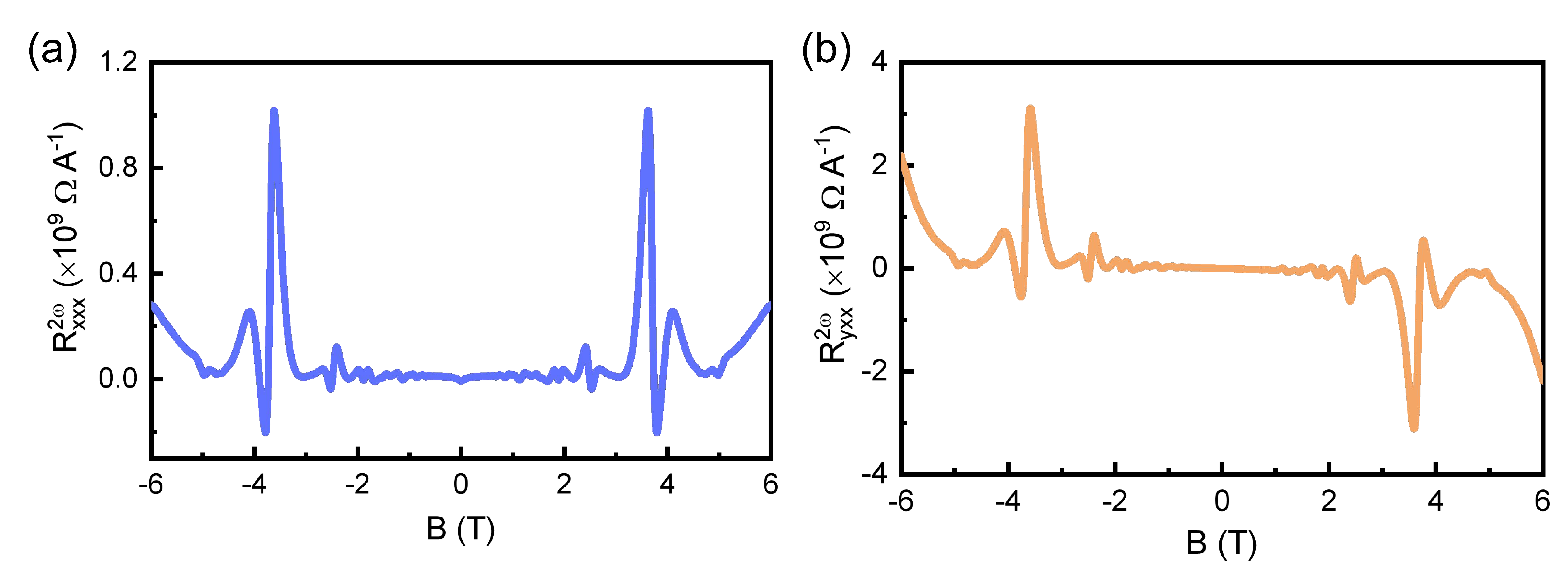}
\caption{Simulated nonlinear transport oscillations for magnetic-field dependent resistance.
(a--b) Fitting oscillations of $R_{xxx}^{2\omega}$ (a) and $R_{yxx}^{2\omega}$ (b) with $\lambda\neq0$ and finite RSOI.}
\label{fig:4}
\end{figure*}

The theoretical results are shown in Figs.~\ref{fig:4}(a--b).
The magnetic field modulates the occupation and spin composition of the Landau levels and hence the available scattering states.
At lower fields, successive levels cross the chemical potential at smaller field intervals, giving rise to closely spaced, weak oscillations, including the structures.
As the level spacing increases, fewer spin-split levels control transport near the chemical potential, and the oscillatory features become more separated.
The different amplitudes of longitudinal and transverse second-order resistance distinguish the weight and phase projections in the voltage readout.

At zero magnetic field, TRS is intact and imposes stringent constraints on the nonlinear conductivity tensor $\chi_{ijk}$.
Consequently, $E_{yxx}^{2\omega}$ is nearly zero, in agreement with its odd parity under $B$.
$E_{xxx}^{2\omega}$ is substantially suppressed relative to the finite-field value.
It remains linearly proportional to $(E_x)^2$ and exhibits almost no temperature dependence.
Further experimental and theoretical analysis is presented in Supplemental Material~S9.

\subsection{Phase shift with respect to the first-order SdH oscillations}
\label{Sec3p3_phase}

In the relatively low-field regime ($|B| < 3\ \mathrm{T}$), the oscillations of $R_{xxx}^{2\omega}$ and $R_{yxx}^{2\omega}$ share a common oscillation period and exhibit an approximate $\pi/2$ phase shift with respect to the first-order SdH oscillations [Figs.~\ref{fig:1}(b--d)].
The $\pi/2$ phase shift evidences the presence of spin texture.
In transport measurements, the first-order SdH oscillations reflect the DOS at Fermi level, whereas the second-order response originates from asymmetric scattering of carriers between distinct energy states.
A net second-order current emerges when the number of scattering holes differs between the $+k$ and $-k$ states on the Fermi surface.
In RSOI systems, spin-momentum locking dictates that the $+k$ and $-k$ states carry opposite spins.
If the spin texture is purely in-plane and rotationally symmetric, the contributions of $+k$ and $-k$ to the second-order current would cancel exactly.
The out-of-plane spin component induced by $\lambda k_y\sigma_z$ breaks this symmetry, allowing the $+k/-k$ imbalance from skew scattering to generate a net nonlinear response.
This second-order signal is proportional to the energy derivative of the spin-dependent transport weight and captures the full evolution of $E_{\text{F}}$ across Landau levels.

When the Fermi level $E_{\text{F}}$ lies in a mobility gap between extended states, dissipative bulk transport is suppressed, giving a minimum in $\rho_{xx}$ together with a Hall plateau in $R_{xy}$.
Correspondingly, both $R_{xxx}^{2\omega}$ and $R_{yxx}^{2\omega}$ are suppressed in the measured traces, marked by the purple vertical dashed line in Figs.~\ref{fig:1}(b--d).
Upon increasing $B$, $E_{\text{F}}$ moves to the lower-energy flank of the Landau level.
Owing to the RSOI and out-of-plane spin texture, the occupied states exhibit a specific spin polarization, with a dominant $+k$ contribution.
$R_{xxx}^{2\omega}$ and $R_{yxx}^{2\omega}$ emerge and reach peak values simultaneously.
When the Landau level is half-filled, a spectral distribution is assumed to be locally symmetric about $E_{\text{F}}$.
The occupation-weighted integrand of the nonlinear response is odd about $E_{\text{F}}$, contributions from energies equally spaced above and below $E_{\text{F}}$ cancel pairwise, resulting in the energy derivative returning to zero and both $R_{xxx}^{2\omega}$ and $R_{yxx}^{2\omega}$ vanish again, even though the DOS at $E_{\text{F}}$ is maximal and $\rho_{xx}$ attains the SdH maximum, as marked by the red dashed line in Figs.~\ref{fig:1}(b--d).
Further raising $E_{\text{F}}$ to the upper flank reverses the sign of the second-order response as the spin character of the participating states reverses.
The $-k$ contribution overtakes the $+k$ contribution, and the net second-order response reverses sign.
Both $R_{xxx}^{2\omega}$ and $R_{yxx}^{2\omega}$ increase in the opposite polarity and exhibit reversed peaks.
Once $E_{\text{F}}$ enters the next mobility gap, $\rho_{xx}$ falls back to a minimum, and the second-order signals are suppressed again, as denoted by the green dashed line in Figs.~\ref{fig:1}(b--d).
Therefore, observing the $\pi/2$ phase shift confirms the presence of a symmetry-breaking spin texture.

At higher fields, both the occupations of the spin-mixed Landau levels and their scattering weights change, so that the second-order signal reflects both the transport weight itself and its energy derivative.
Their relative contributions determine the positions of the extrema, allowing the phase shift to depart from a quarter cycle.
The full calculation retains these effects together with the chemical-potential correction required to maintain a fixed hole density.

\subsection{Angular dependence analysis}
\label{Sec3p4_angular}

The crystallographic dependence can be understood within the single-mirror model introduced above.
For current along $[100]$, the preserved mirror $M_y$ preserves the longitudinal current and voltage directions, requiring an even longitudinal response and an odd transverse response.
For a $[110]$ drive, the same operation maps the current onto $[\bar{1}10]$, so the longitudinal response along a fixed $[110]$ channel is not constrained to have a definite parity.
This arises because a $[110]$ current has components along both $[100]$ and $[010]$, giving rise to both individual and mixed contributions in the quadratic response.

Spin splitting and Landau quantization modify the states available for transport and their scattering weights, allowing these contributions to evolve differently with field.
Figure~\ref{fig:2}(a) shows this evolution.
Before oscillations emerge (below about 1 T), the longitudinal voltage is dominated by a broad even background.
As $B$ increases, oscillations begin to appear and demonstrate predominantly odd oscillations.
Remarkably, the corresponding extrema at opposite fields are not strictly equal and opposite, indicating that an even contribution persists.
This evolution reflects a changing balance between two allowed responses within the same symmetry setting, while the transverse signal remains predominantly odd [Fig.~\ref{fig:2}(b)].

If the mixed contribution vanished, the two odd electric fields would be equal.
The probe separations, $L=200\ \mu\mathrm{m}$ and $W=35\ \mu\mathrm{m}$, would then give a longitudinal-to-transverse voltage ratio of approximately 5.7.
The ratio of the root-mean-square longitudinal and transverse odd voltages extracted from Fig.~\ref{fig:2} over field magnitudes of 1.2--3.5 T is approximately 0.35, corresponding to an electric-field ratio of approximately 0.06 after correcting for the probe separations.
In the tensor expressions, the mixed contribution enters the two odd responses with opposite signs.
This contrast therefore identifies substantial cancellation in the longitudinal response and reinforcement in the transverse response.

The even contributions also combine differently in the two measurement directions, consistent with a clear longitudinal background and a much weaker transverse even component.
Together, the $[100]$ and $[110]$ measurements reveal how directional nonlinear contributions add or cancel, identifying responses that the $[100]$ measurements alone cannot separate.
Further analysis details are shown in Supplemental Material~S10.

\section{Conclusion}
\label{Sec4_conclusion}

We have reported a joint study of linear and second-order nonlinear magnetotransport in Ge/SiGe 2DHG, measured simultaneously on Hall bars oriented along the $[100]$ and $[110]$ crystallographic directions.
Under a perpendicular magnetic field, both the longitudinal and the transverse second-order signals develop Landau-level-modulated oscillations that are shifted by approximately $\pi/2$ with respect to the first-order SdH oscillations over selected low-field intervals.
Because the second-order response is an energy-differential quantity, it probes the occupation and the energy gradient of the states at the Fermi level rather than the density of states alone, and it resolves the fragile $\nu=8/3$ fractional state that leaves no discernible signature in either $\rho_{xx}$ or $R_{xy}$.
The magnetic-field parities of the two channels are orientation dependent.
Along $[100]$, the longitudinal (transverse) response is predominantly even (odd) in $B$.
Along $[110]$, the longitudinal channel exhibits a field-driven parity crossover and becomes odd dominated once quantum oscillations set in, while the transverse channel remains odd.
Linear magnetotransport shows no comparable crystallographic fingerprint, which demonstrates that the nonlinear response is governed not only by Landau quantization but also by the in-plane symmetry of the hole system.

A scaling analysis of the second-order fields against the linear conductivity separates the underlying mechanisms.
At finite field, both channels acquire strong temperature dependence, and the response scales with $\sigma_{xx}^2$, which identifies antisymmetric skew scattering governed by remote charged disorder.
A minimal single-mirror Hamiltonian, in which a $\lambda k_y\sigma_z$ term supplements RSOI, reproduces the observed field parities, and the Zeeman splitting explains the linear growth of the nonlinear coefficient with $B$.
Rotation of the nonlinear tensor into the $[110]$ basis further accounts for the enhanced odd longitudinal signal.
Taken together, these results establish harmonic nonlinear transport as a symmetry-resolved probe of the device-scale electrostatic environment in hole systems, linking the spin texture and the directional symmetry breaking to the remote disorder that limits charge noise and coherence in hole-spin qubits.

\acknowledgments{This work was supported by the Young Scientists Fund of the National Natural Science Foundation of China (Grant No. 12304099, No. 12204054), the Beijing Academy of Quantum Information Sciences (Grant No. BAQISY26NG262701), and the National Natural Science Foundation of China (Grant No. 12374469).}

The authors declare no competing interests.

\clearpage
\bibliographystyle{apsrev4-2}
\bibliography{bibliography}

\end{document}


\title{Supplemental Material\texorpdfstring{\\}{ }Nonlinear Quantum Transport in a Ge/SiGe Two-Dimensional Hole Gas}

\author{Yulei Zhang}
\thanks{These authors contributed equally to this work.}
\affiliation{Beijing Academy of Quantum Information Sciences, Beijing 100193, China}
\affiliation{Center for Carbon-based Electronics and Key Laboratory for the Physics and Chemistry of Nanodevices, School of Electronics, Peking University, Beijing 100871, China}

\author{Zhanning Wang}
\thanks{These authors contributed equally to this work.}
\affiliation{Instituto de Ciencia de Materiales de Madrid (ICMM)-Consejo Superior de Investigaciones Cient\'{i}ficas (CSIC), 28049 Madrid, Spain}

\author{\manualauthormarks Jiankun Li,\textsuperscript{1,*,\textdagger}}
\thanks{To whom all correspondence should be addressed: Jiankun Li}
\affiliation{Beijing Academy of Quantum Information Sciences, Beijing 100193, China}

\author{Zhenzhen Kong}
\thanks{These authors contributed equally to this work.}
\affiliation{Beijing Superstring Academy of Memory Technology, Beijing 100176, China}
\affiliation{Hefei National Laboratory, Hefei 230088, China}

\author{Hongzhang Wang}
\affiliation{Beijing Academy of Quantum Information Sciences, Beijing 100193, China}

\author{Wendong Bian}
\affiliation{Beijing Academy of Quantum Information Sciences, Beijing 100193, China}

\author{Tianming Chang}
\affiliation{Center for Carbon-based Electronics and Key Laboratory for the Physics and Chemistry of Nanodevices, School of Electronics, Peking University, Beijing 100871, China}

\author{Zhengshan Guo}
\affiliation{Beijing Academy of Quantum Information Sciences, Beijing 100193, China}

\author{Yongfeng Wang}
\thanks{To whom all correspondence should be addressed: Yongfeng Wang}
\affiliation{Center for Carbon-based Electronics and Key Laboratory for the Physics and Chemistry of Nanodevices, School of Electronics, Peking University, Beijing 100871, China}

\author{Guilei Wang}
\thanks{To whom all correspondence should be addressed: Guilei Wang}
\affiliation{Beijing Superstring Academy of Memory Technology, Beijing 100176, China}
\affiliation{Hefei National Laboratory, Hefei 230088, China}

\author{Tian Pei}
\thanks{To whom all correspondence should be addressed: Tian Pei}
\affiliation{Beijing Academy of Quantum Information Sciences, Beijing 100193, China}

\date{\today}
\maketitle

\clearpage

\noindent\textbf{This file includes:}

\noindent{\itshape\underline{\ref{sec:S1} Thin film growth and device fabrication}}\\
\hspace*{2.2em}\ref{subsec:S1A} Introduction of Ge/SiGe quantum well structure\\
\hspace*{2.2em}\ref{subsec:S1B} Surface of the Ge/SiGe heterostructure scanned by atomic force microscopy (AFM)\\
\hspace*{2.2em}\ref{subsec:S1C} Hall device preparation\\
\vspace{4pt}\\
\noindent{\itshape\underline{\ref{sec:S2} Fundamental electrical characterizations of the Hall bar devices}}\\
\hspace*{2.2em}\ref{subsec:S2A} Transport measurement methods\\
\hspace*{2.2em}\ref{subsec:S2B} Magnetotransport measurements\\
\hspace*{2.2em}\ref{subsec:S2C} Analysis of scattering mechanisms\\
\hspace*{2.2em}\ref{subsec:S2D} Relaxation time scale\\
\vspace{4pt}\\
\noindent{\itshape\underline{\ref{sec:S3} Additional characterization of second-order nonlinear response}}\\
\hspace*{2.2em}\ref{subsec:S3A} Hall-bar reversal measurements\\
\hspace*{2.2em}\ref{subsec:S3B} Nonlinear quantum transports with different contact configurations\\
\vspace{4pt}\\
\noindent{\itshape\underline{\ref{sec:S4} Ruling out other origins for nonlinear response}}\\
\hspace*{2.2em}\ref{subsec:S4A} Accidental contact junctions\\
\hspace*{2.2em}\ref{subsec:S4B} Second-order signal phase acquisition via lock-in detection\\
\hspace*{2.2em}\ref{subsec:S4C} Exclusion of thermoelectric effects induced by Joule heating\\
\hspace*{2.2em}\ref{subsec:S4D} Frequency dependence of nonlinear transport response\\
\vspace{4pt}\\
\noindent{\itshape\underline{\ref{sec:S5} Temperature dependence of the nonlinear response}}\\
\vspace{4pt}\\
\noindent{\itshape\underline{\ref{sec:S6} Quantum kinetic theory of finite-field second-order transport}}\\
\hspace*{2.2em}\ref{subsec:S6A} Disorder statistics and matrix elements\\
\hspace*{2.2em}\ref{subsec:S6B} Disorder-averaged quantum kinetic equation\\
\hspace*{2.2em}\ref{subsec:S6C} Conductivity functional\\
\hspace*{2.2em}\ref{subsec:S6D} Coordinate shifts and side-jump transport\\
\hspace*{2.2em}\ref{subsec:S6E} Poisson skew scattering\\
\hspace*{2.2em}\ref{subsec:S6F} Fermi-surface selection and energy derivatives\\
\hspace*{2.2em}\ref{subsec:S6G} Quasistatic limit and comparison with experiment\\
\vspace{4pt}\\
\noindent{\itshape\underline{\ref{sec:S7} Symmetry analysis and the eight switching configurations}}\\
\hspace*{2.2em}\ref{subsec:S7A} Exact zero conditions\\
\hspace*{2.2em}\ref{subsec:S7B} Mirror symmetry and field parity\\
\hspace*{2.2em}\ref{subsec:S7C} Spin texture\\
\vspace{4pt}\\
\noindent{\itshape\underline{\ref{sec:S8} Origin of the linear spin-orbit interaction}}\\
\vspace{4pt}\\
\noindent{\itshape\underline{\ref{sec:S9} Experimental and theoretical analysis of zero-field transport}}\\
\hspace*{2.2em}\ref{subsec:S9A} Temperature stability of the second-order nonlinear response at zero magnetic field\\
\hspace*{2.2em}\ref{subsec:S9B} Model and response convention\\
\hspace*{2.2em}\ref{subsec:S9C} Quasistatic quantum metric and Berry curvature contributions\\
\hspace*{2.2em}\ref{subsec:S9D} Clean finite-frequency response\\
\vspace{4pt}\\
\noindent{\itshape\underline{\ref{sec:S10} Symmetry-resolved angular dependence of the second-order response}}

\begin{figure}[htbp]
{\raggedright\large\bfseries SM Figure~\ref*{fig:S1}\par}
\centering
\includegraphics[width=0.333\columnwidth]{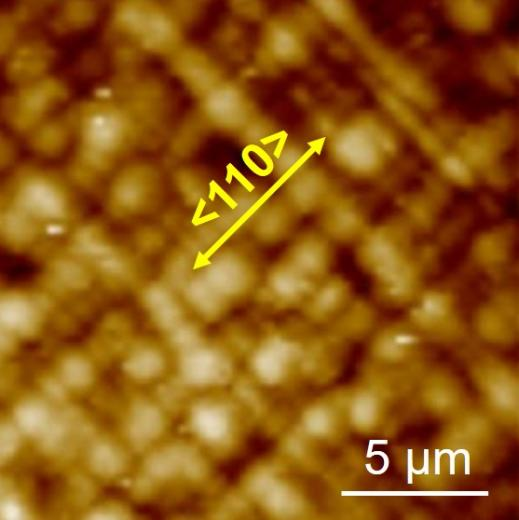}
\caption{AFM surface morphology of Ge/SiGe heterostructure.}
\label{fig:S1}
\end{figure}

\vspace{18pt}
\noindent\textbf{Figs.~\ref{fig:S1}--\ref{fig:S14}}

\noindent\hspace*{2.2em}\textbf{\ref{fig:S1}} $|$ AFM surface morphology of Ge/SiGe heterostructure.\\
\hspace*{2.2em}\textbf{\ref{fig:S2}} $|$ Preparation of the Hall bar devices.\\
\hspace*{2.2em}\textbf{\ref{fig:S3}} $|$ Longitudinal resistivity $\rho_{xx}$ versus $1/B$.\\
\hspace*{2.2em}\textbf{\ref{fig:S4}} $|$ Log plot of mobility versus carrier density.\\
\hspace*{2.2em}\textbf{\ref{fig:S5}} $|$ Second-order nonlinear voltages vs.\ squared excitation current.\\
\hspace*{2.2em}\textbf{\ref{fig:S6}} $|$ Eight-contact Hall bar device and second-order voltages.\\
\hspace*{2.2em}\textbf{\ref{fig:S7}} $|$ Two measurements of the 2DHG.\\
\hspace*{2.2em}\textbf{\ref{fig:S8}} $|$ Magnetic-field dependence of second-order $V_{xxx}^{2\omega}$ and $V_{yxx}^{2\omega}$.\\
\hspace*{2.2em}\textbf{\ref{fig:S9}} $|$ $V^{2\omega}$ as a function of $(I^\omega)^2$ at different driving frequencies.\\
\hspace*{2.2em}\textbf{\ref{fig:S10}} $|$ Temperature-dependent linear longitudinal response.\\
\hspace*{2.2em}\textbf{\ref{fig:S11}} $|$ Temperature-dependent linear transverse response.\\
\hspace*{2.2em}\textbf{\ref{fig:S12}} $|$ Temperature dependence of longitudinal conductivity.\\
\hspace*{2.2em}\textbf{\ref{fig:S13}} $|$ Band dispersion and spin texture on the Fermi surface.\\
\hspace*{2.2em}\textbf{\ref{fig:S14}} $|$ Temperature dependence of second-order nonlinear transport at $B = 0\ \mathrm{T}$.

\vspace{18pt}
\noindent\textbf{\hyperref[sec:references]{References}}

\clearpage

\section{Thin film growth and device fabrication}
\label{sec:S1}
\subsection{Introduction of Ge/SiGe quantum well structure}
\label{subsec:S1A}

The Si$_{0.2}$Ge$_{0.8}$/Ge heterostructure was epitaxially grown on an 8-inch Si (001) wafer by reduced pressure chemical vapor deposition (RPCVD) technology.
Prior to epitaxial growth, dilute hydrofluoric acid (HF:H$_2$O 1:100) was used to eliminate the natural oxide layer on the wafer surface.
Dichlorosilane (SiH$_2$Cl$_2$) and germane (GeH$_4$) were employed as precursors for the Si$_{0.2}$Ge$_{0.8}$ layer, whereas only germane served as the precursor for pure Ge layer.
A constant H$_2$ carrier gas flow of 20 standard liters per minute was applied to deliver the precursors.
A $1.7\ \mu\mathrm{m}$-thick Ge layer was deposited on the Si wafer via a two-step growth process to form the virtual substrate of the entire heterostructure.
An annealing at 820 $^\circ$C for 20 minutes was followed to minimize the defect density.
A thick, fully relaxed graded Si$_{1-x}$Ge$_x$ (with x continuously varying from 0 to 0.8) buffer layer was then grown.
Subsequently, a 350 nm Si$_{0.2}$Ge$_{0.8}$ bottom barrier layer was followed at 650 $^\circ$C.
An 11 nm strained Ge quantum well, a 34 nm Si$_{0.2}$Ge$_{0.8}$ top barrier, and finally a 2 nm Si cap were deposited to complete the full thin-film structure.
The top three layers were obtained at 500 $^\circ$C.
When the film is exposed to air, the surface silicon cap rapidly oxidizes to SiO$_2$.

\subsection{Surface of the Ge/SiGe heterostructure scanned by atomic force microscopy (AFM)}
\label{subsec:S1B}

An AFM topography image of the Ge/Si$_{0.2}$Ge$_{0.8}$ heterostructure surface is illustrated in Fig.~\ref{fig:S1}.
Strain relaxation induced cross-hatch morphology aligns along the $\langle 110 \rangle$ crystallographic direction, which serves as an indicator for the crystallographic orientation of the film.
The root-mean-square surface roughness is 1.8 nm.

\subsection{Hall device preparation}
\label{subsec:S1C}

\begin{figure}[htbp]
{\raggedright\large\bfseries SM Figure~\ref*{fig:S2}\par}
\centering
\includegraphics[width=\columnwidth]{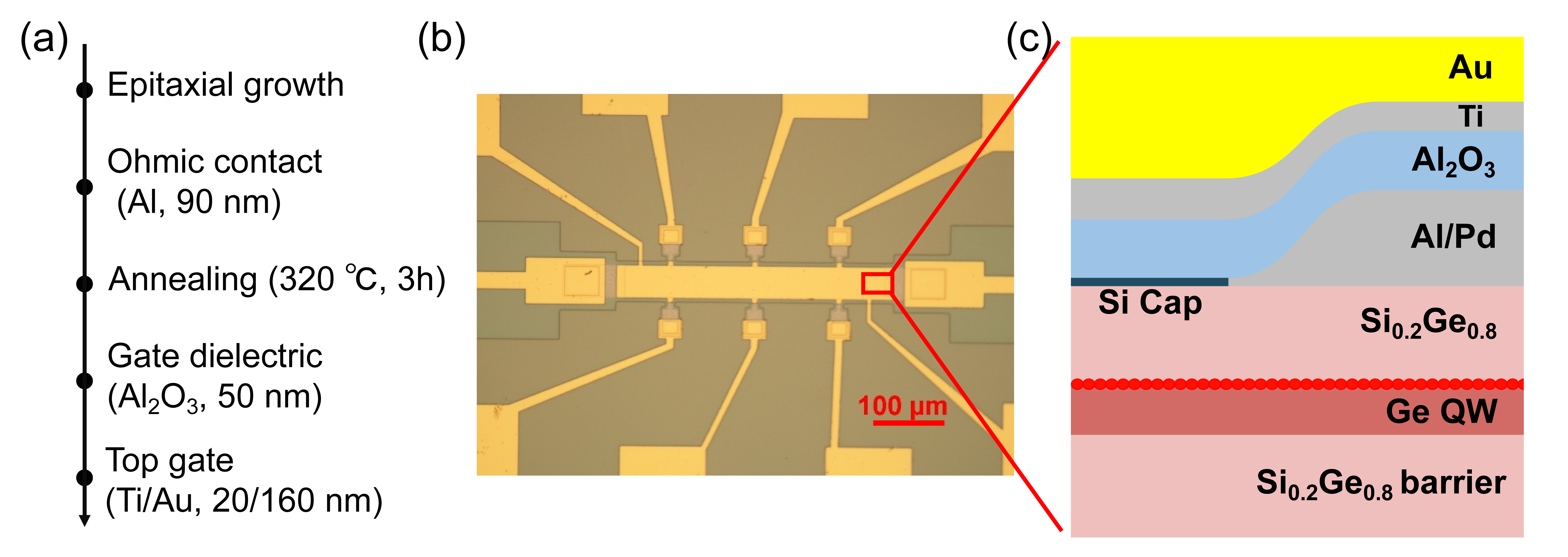}
\caption{Preparation of the Hall bar devices.
(a) Fabrication flow chart of the Hall bar devices.
(b) Optical micrograph of a fabricated Hall bar device.
(c) Cross-section structure of the red-boxed region in (b).}
\label{fig:S2}
\end{figure}

\begin{figure}[htbp]
{\raggedright\large\bfseries SM Figure~\ref*{fig:S3}\par}
\centering
\includegraphics[width=0.5\columnwidth]{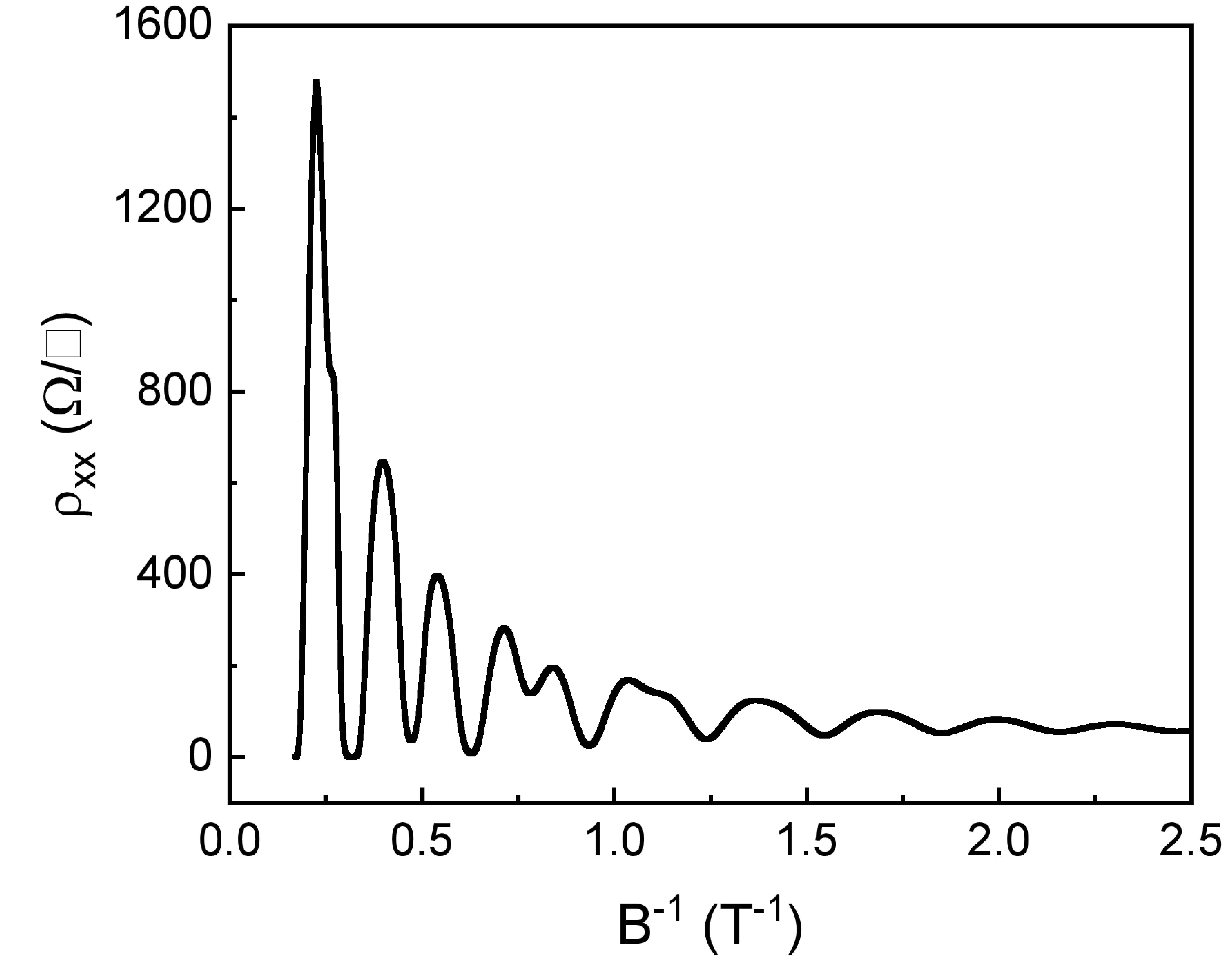}
\caption{Longitudinal resistivity $\rho_{xx}$ versus $1/B$.
The presence of a single oscillation period indicates that only one carrier species contributes to the quantum oscillations.}
\label{fig:S3}
\end{figure}

\begin{figure}[htbp]
{\raggedright\large\bfseries SM Figure~\ref*{fig:S4}\par}
\centering
\includegraphics[width=0.5\columnwidth]{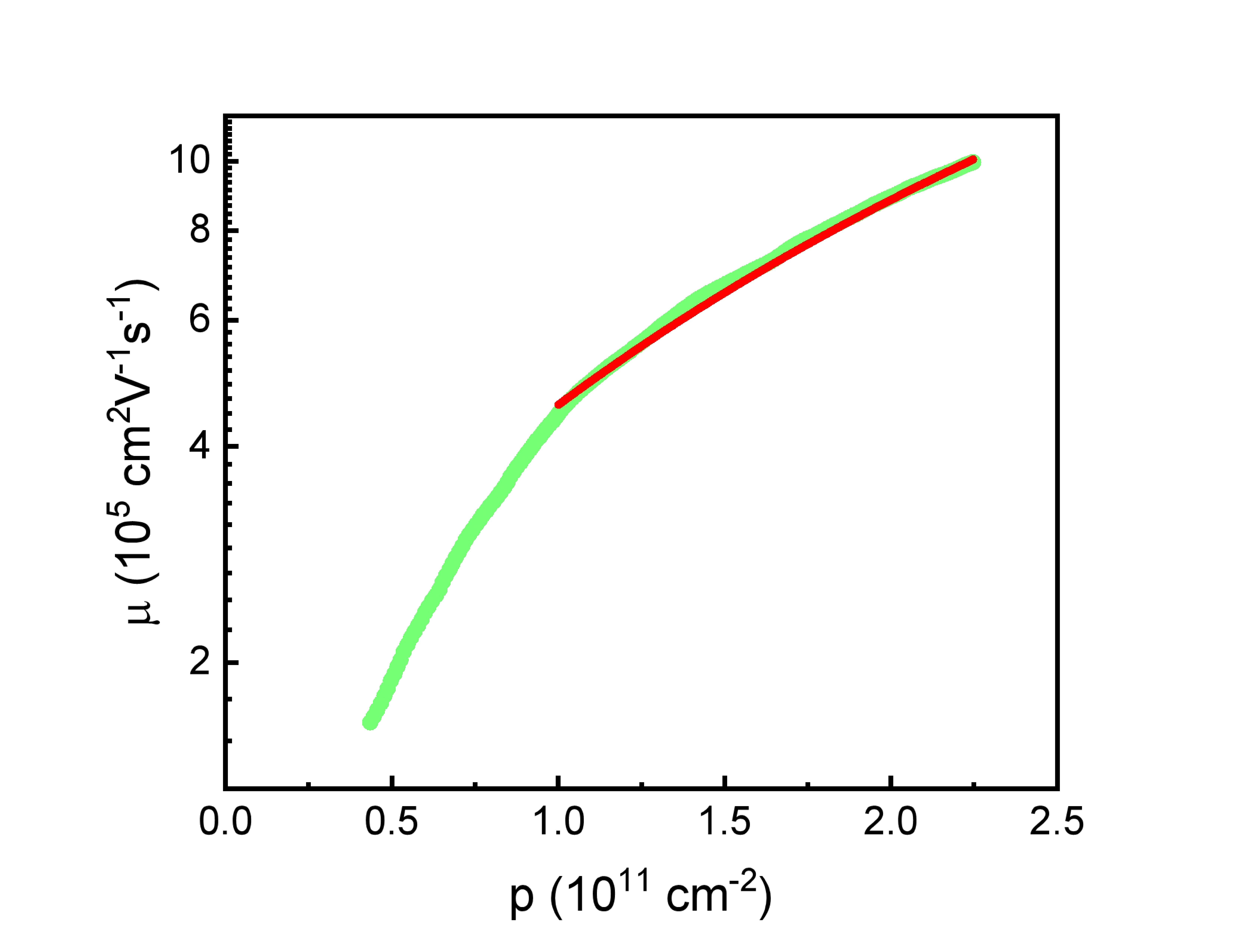}
\caption{Log plot of the mobility versus carrier density.
The region where the mobility varies as a power-law function of the density is fitted by a red line.}
\label{fig:S4}
\end{figure}

\begin{figure}[htbp]
{\raggedright\large\bfseries SM Figure~\ref*{fig:S5}\par}
\centering
\includegraphics[width=0.667\columnwidth]{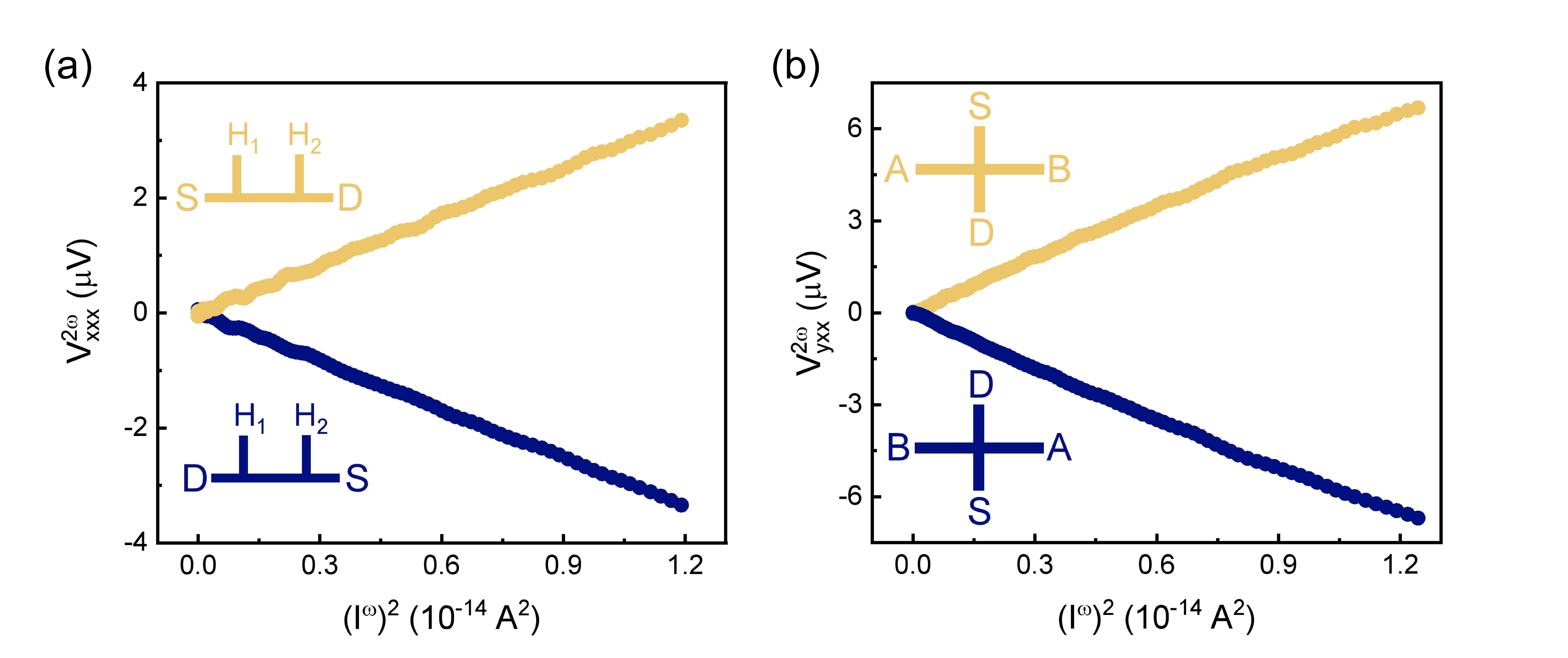}
\caption{Second-order nonlinear voltages as a function of the squared excitation current.
Both longitudinal $V_{xxx}^{2\omega}$ (a) and $V_{yxx}^{2\omega}$ (b) exhibit a linear dependence on $(I^\omega)^2$.
The Hall bar sketches in each panel denote two reversed electric field injection geometries.}
\label{fig:S5}
\end{figure}

Field effect transistors adopting Hall bar geometries aligned parallel to the [100] and [110] crystallographic axes were prepared.
To electrically isolate the active regions and suppress parasitic leakage currents, mesa structures were first defined on the substrate by reactive ion etching.
Ohmic contacts to the quantum well were formed by laser direct-write lithography with S1813 photoresist to define the Al electrode geometry, deposition and lift-off of a 90 nm Al layer, and subsequent in-diffusion driven by annealing at 320 $^\circ$C.
A 50 nm Al$_2$O$_3$ dielectric layer was next grown by atomic layer deposition, followed by electron-beam evaporation of a Ti/Au (20/160 nm) top-gate stack.
The fabrication process is depicted in Fig.~\ref{fig:S2}(a).
Figure~\ref{fig:S2}(b) shows an optical micrograph of the Hall bar device, while Fig.~\ref{fig:S2}(c) displays the cross-section structural diagram of the red-boxed region in Fig.~\ref{fig:S2}(b).
The position of the two-dimensional hole gas (2DHG) is indicated by the red dots in Fig.~\ref{fig:S2}(c).

\section{Fundamental electrical characterizations of the Hall bar devices}
\label{sec:S2}
\subsection{Transport measurement methods}
\label{subsec:S2A}

Transport measurements were performed in a Physical Property Measurement System (PPMS, Quantum Design) at 1.7 K.
The wiring configuration is shown in Fig.~1(a) of the main text.
For low frequency measurements, an excitation sinusoidal voltage $V_\omega=V\sin\omega t$ with a main frequency $\omega/(2\pi)=17.77$ Hz was applied to the Hall bar device by a source meter (LI5650, NF Corporation).
Fundamental and second-order voltage signals along both longitudinal and transverse directions were acquired simultaneously via SR830 lock-in amplifiers from Stanford Research Systems.
For a purely resistive response, the fundamental voltages were in phase (0$^\circ$) with the drive voltage.
A source measurement unit (Keithley 2400) was employed for top-gate voltage application and leakage current measurements.

\subsection{Magnetotransport measurements}
\label{subsec:S2B}

To further investigate more physical parameters of the two-dimensional hole gas (2DHG), first-order magnetotransport measurements, which have to satisfy the Onsager reciprocity theorem, are conducted on the Hall bar device (Fig.~\ref{fig:S3}).
Since no in-plane magnetic field is applied throughout the measurements, we simply denote the out-of-plane magnetic field as $B$ without any subscript.
The intrinsic longitudinal response is predicted to be even in $B$, whereas the Hall response is odd.
If we define the longitudinal components as:

\begin{equation}\label{eq:S1}
\rho_{xx}^{\text{even}}(B)=\frac{\rho_{xx}(B)+\rho_{xx}(-B)}{2}, \rho_{xx}^{\text{odd}}(B)=\frac{\rho_{xx}(B)-\rho_{xx}(-B)}{2}.
\end{equation}
The Hall components are defined as:

\begin{equation}\label{eq:S2}
\rho_{xy}^{\text{even}}(B)=\frac{\rho_{xy}(B)+\rho_{xy}(-B)}{2}, \rho_{xy}^{\text{odd}}(B)=\frac{\rho_{xy}(B)-\rho_{xy}(-B)}{2}.
\end{equation}
Calculations reveal that the even component accounts for over 98\% of the longitudinal resistivity, while the odd component dominates the Hall resistivity, accounting for about 99.95\%.

The sheet carrier density $p$ and mobility $\mu$ are evaluated from the magnetotransport measurements within $\pm0.2\ \mathrm{T}$.
A standard least-squares linear fit is extracted from the slope of the Hall resistance $R_{xy}$ versus $B$, which is denoted as $S_H$.
Accordingly, the sheet carrier density is:

\begin{equation}\label{eq:S3}
p=\frac{1}{eS_H}=1.54\times10^{11}\,\mathrm{cm}^{-2}
\end{equation}
This method yields the total sheet carriers contributing to the in-plane Hall response.

Upon sweeping $B$, the Fermi surface passes through discrete Landau levels modulated by the magnetic field.
The longitudinal resistivity oscillates periodically with $1/B$ (Fig.~\ref{fig:S3}).
We can therefore infer the hole density participating in the quantum oscillations via the relation $\nu=ph/(eB)$, where $\nu$ is the filling factor.
This calculation yields a density of $1.54\times10^{11}$ cm$^{-2}$, nearly identical to the value extracted from the low-field Hall measurement.
This agreement shows that the ordinary Hall slope and the quantum oscillations originate from the same dominant hole population, which means single band occupancy in the quantum well.

According to the two-dimensional conductance formula of the Drude model, we have the carrier mobility:

\begin{equation}\label{eq:S4}
\mu=\frac{S_H}{\rho_{xx}(B=0)}=68.8\ \mathrm{m}^2\,\mathrm{V}^{-1}\,\mathrm{s}^{-1}=6.88\times10^5\ \mathrm{cm}^2\,\mathrm{V}^{-1}\,\mathrm{s}^{-1}.
\end{equation}
This mobility quantifies the momentum-relaxing transport response per unit electric field and establishes that the device is in a high-mobility regime.

\subsection{Analysis of scattering mechanisms}
\label{subsec:S2C}

We now focus on the density dependence of the mobility, which is shown in Fig.~\ref{fig:S4}.
At low achievable carrier densities (about $p<1.0\times10^{11}\ \mathrm{cm}^{-2}$), owing to hole-hole interactions and strong disorder, $p$ decreases rapidly with reducing $\mu$.
This behavior goes beyond the scope of this work.
As $p$ ranges from $1.0\times10^{11}\ \mathrm{cm}^{-2}$ to $2.2\times10^{11}\ \mathrm{cm}^{-2}$, the mobility varies as a power-law function of the carrier density ($\mu\propto p^\alpha$).
The fitted value of $\alpha$ is approximately 1.52, indicating that the mobility is limited by scattering by remote charged impurities, as previously observed in Si/SiGe and Ge/SiGe quantum wells.

\subsection{Relaxation time scale}
\label{subsec:S2D}

The Dingle ratio, defined as the ratio of transport lifetime $\tau_{\text{t}}$ and quantum lifetime $\tau_{\text{q}}$, is widely used to identify the dominant scattering mechanisms in 2DHG.
In a single band Drude description, $\tau_{\text{t}}=\mu m^*/e$ dominates how rapidly scattering destroys the directed momentum responsible for the electrical current, where $e$ is the elementary charge and $m^*$ is the effective hole mass.
The transport lifetime is obtained as 25.5 ps, with $m^*=0.065m_0$ and $\mu=68.8\ \mathrm{m}^2\,\mathrm{V}^{-1}\,\mathrm{s}^{-1}$.
The quantum time $\tau_{\text{q}}$ is the lifetime of a single-particle momentum eigenstate, which can be extracted from the low-field Shubnikov-de Haas (SdH) oscillations.
After subtracting a smooth magnetoresistance background, the oscillatory component can be rewritten as:

\begin{equation}\label{eq:S5}
\Delta\rho_{xx}=4\rho_0 X(T)\exp\!\left(-\frac{\pi}{\omega_c\tau_{\text{q}}}\right)
\end{equation}
where $X(T)=\frac{2\pi^2 k_{\text{B}} T/(\hbar\omega_c)}{\sinh\!\left(2\pi^2 k_{\text{B}} T/(\hbar\omega_c)\right)}$ and $\omega_c=eB/m^*$.
The stated quantum lifetime $\tau_{\text{q}}\simeq0.53\ \mathrm{ps}$ corresponds to the Landau-level broadening $\hbar/(2\tau_{\text{q}})\simeq0.62\ \mathrm{meV}$, giving the Dingle ratio $\tau_{\text{t}}/\tau_{\text{q}}\simeq48.1$.

For a simple estimate, the Fermi wavevector of a 2D circular Fermi surface with twofold Kramers degeneracy is:

\begin{equation}\label{eq:S6}
k_{\text{F}} = \sqrt{2\pi p} = 9.84 \times 10^7\ \mathrm{m}^{-1}
\end{equation}
The effective impurity distance is therefore:

\begin{equation}\label{eq:S7}
d = \frac{1}{2k_{\text{F}}}\sqrt{\frac{\tau_{\text{t}}}{\tau_{\text{q}}} } = 35.2\ \mathrm{nm}
\end{equation}
This length is remarkably close to the distance between the 2DHG and the dielectric layer, supporting the interpretation that the dominant momentum scattering originates from long-range charged disorder located away from the center of the 2DHG.

\section{Additional characterization of second-order nonlinear response}
\label{sec:S3}
\subsection{Hall-bar reversal measurements}
\label{subsec:S3A}
The directions of $V_{xxx}^{2\omega}$ and $V_{yxx}^{2\omega}$ are independent of the direction of the injected current $I^\omega$.
If we change the measurement configuration of the Hall bar, which means the driving voltage and the probe connections are reversed simultaneously, both $V_{xxx}^{2\omega}$ and $V_{yxx}^{2\omega}$ switch signs.
The second-order voltages for the two reversed injection geometries are shown in Fig.~\ref{fig:S5}.

\subsection{Nonlinear quantum transports with different contact configurations}
\label{subsec:S3B}
\begin{figure}[htbp]
{\raggedright\large\bfseries SM Figure~\ref*{fig:S6}\par}
\centering
\includegraphics[width=\columnwidth]{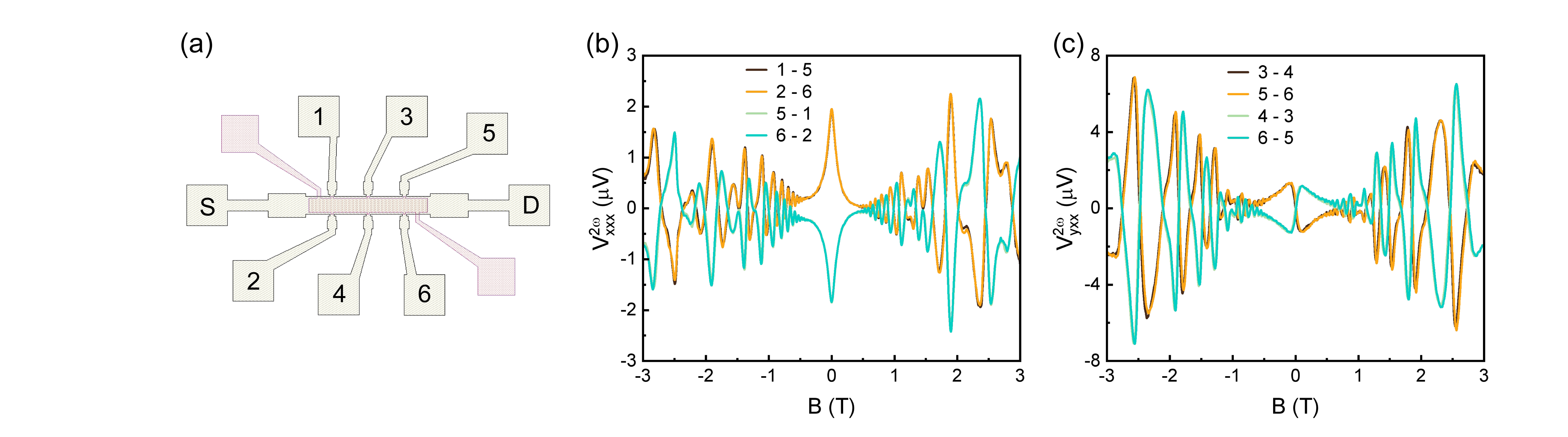}
\caption{(a) Schematic illustration of the eight-contact Hall bar device.
(b) Longitudinal second-order voltage $V_{xxx}^{2\omega}$ and (c) transverse second-order voltage $V_{yxx}^{2\omega}$ as functions of perpendicular magnetic field $B$, measured with different contact pairs indicated in the legends.}
\label{fig:S6}
\end{figure}

\begin{figure}[htbp]
{\raggedright\large\bfseries SM Figure~\ref*{fig:S7}\par}
\centering
\includegraphics[width=\columnwidth]{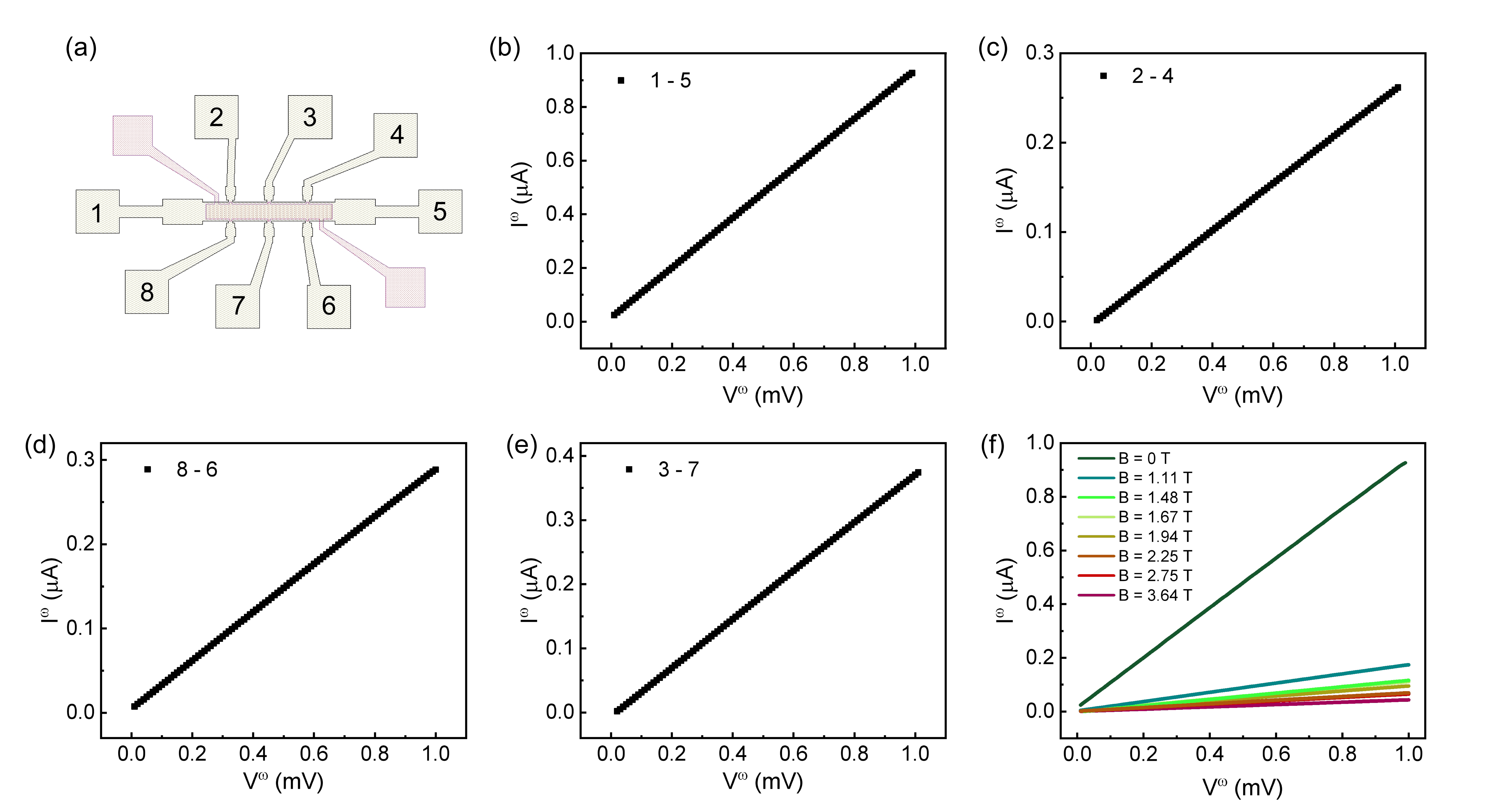}
\caption{Two measurements of the 2DHG.
(a) Schematic illustration of the Hall bar device with labeled electrode numbers.
(b--e) Quasi-DC I--V curves obtained via lock-in measurements between various terminal pairs of the Hall bar.
The linear behavior confirms the absence of contact diode effect at the electrode--2DHG interface.
(f) Quasi-DC I--V curves measured between terminals 1--5 of the Hall bar under different magnetic fields.}
\label{fig:S7}
\end{figure}

\begin{figure}[htbp]
{\raggedright\large\bfseries SM Figure~\ref*{fig:S8}\par}
\centering
\includegraphics[width=0.667\columnwidth]{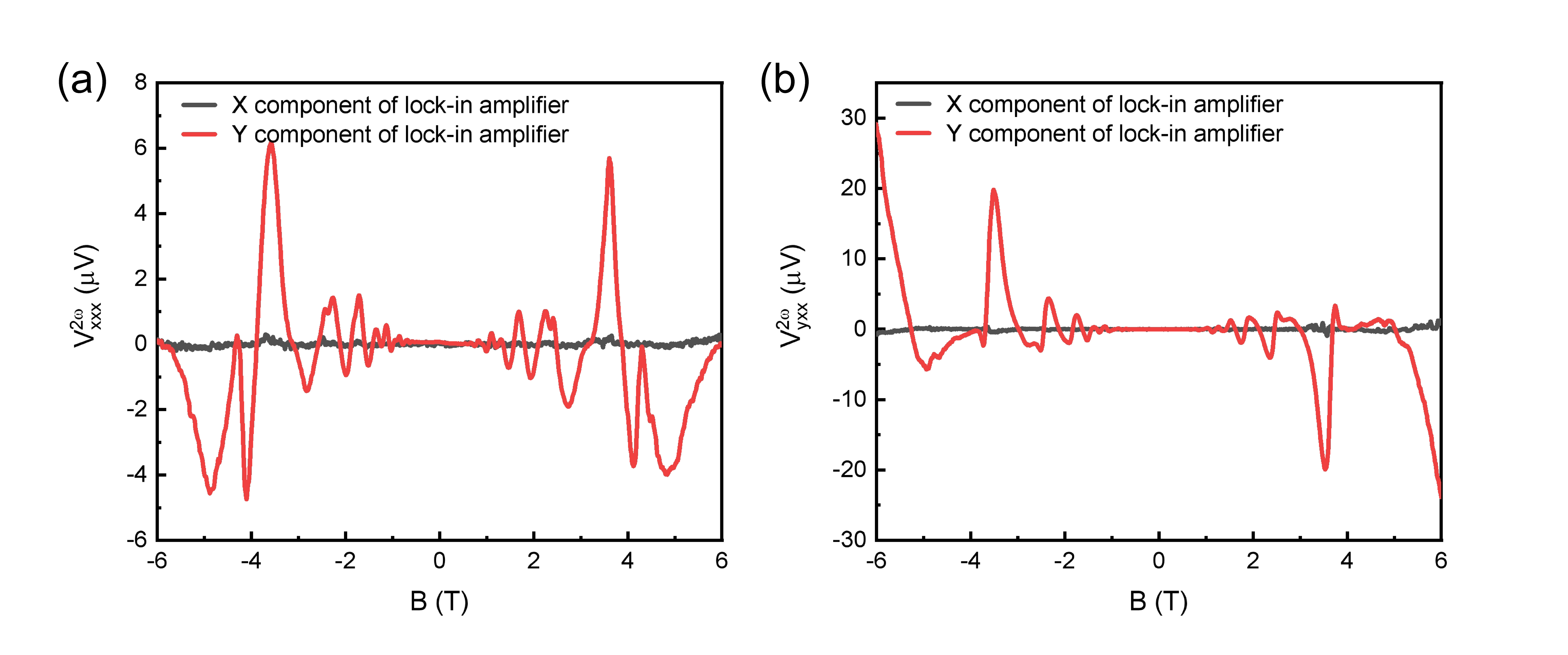}
\caption{Magnetic-field dependence of second-order $V_{xxx}^{2\omega}$ (a) and $V_{yxx}^{2\omega}$ (b).
Black and red traces correspond to the X (in-phase) and Y (quadrature) components of the lock-in amplifier, respectively.
The second-order nonlinear signals are observed in the lock-in Y component, with negligible signal in the X component.}
\label{fig:S8}
\end{figure}

\begin{figure}[htbp]
{\raggedright\large\bfseries SM Figure~\ref*{fig:S9}\par}
\centering
\includegraphics[width=0.667\columnwidth]{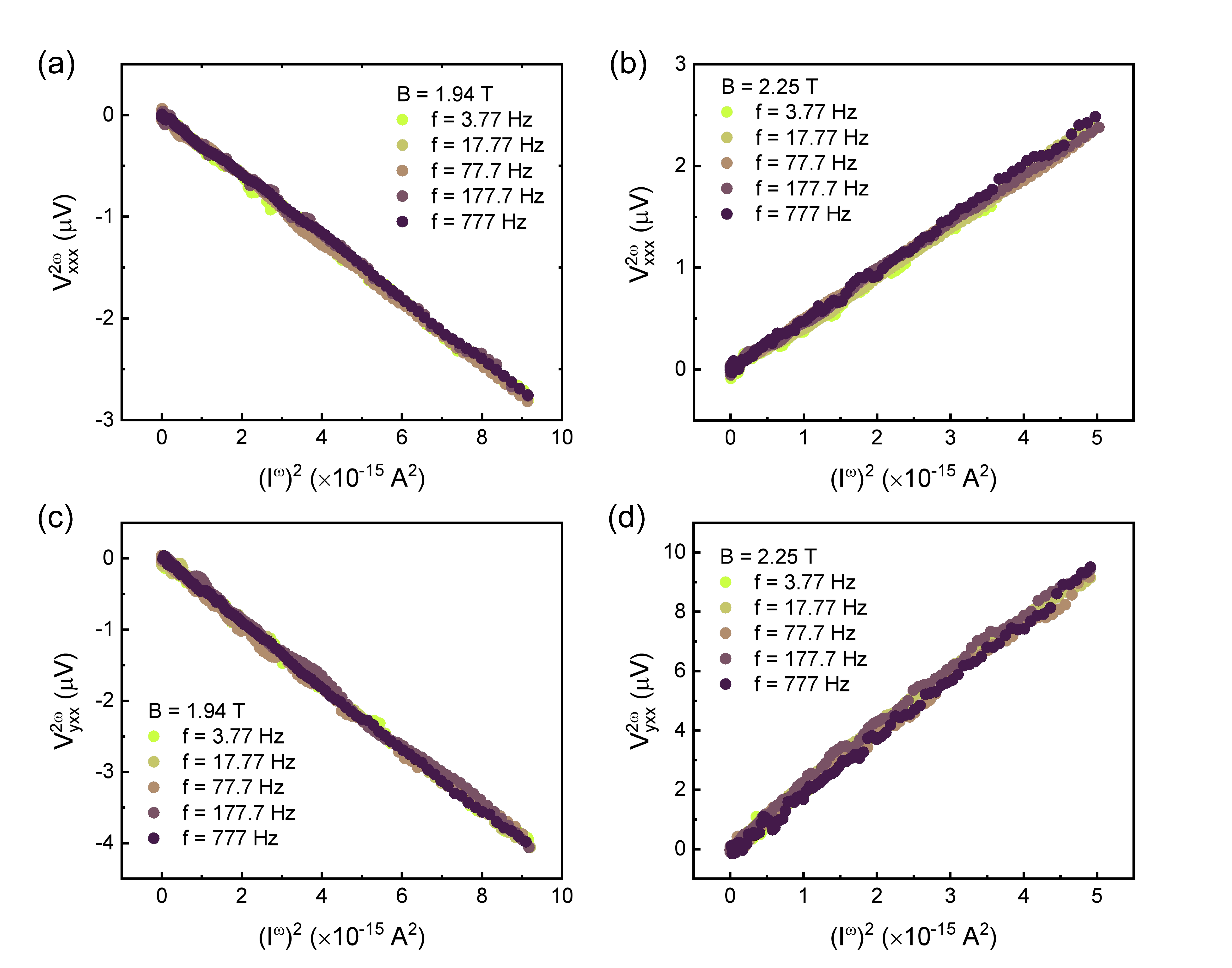}
\caption{$V^{2\omega}$ as a function of $(I_\omega)^2$ measured under different driving frequencies (3.77--777 Hz).
Data points acquired at different frequencies are nearly overlapped for both positive and negative second-order voltages, demonstrating that the second-order transport responses are independent of excitation frequency in low-frequency regime.}
\label{fig:S9}
\end{figure}

\begin{figure}[htbp]
{\raggedright\large\bfseries SM Figure~\ref*{fig:S10}\par}
\centering
\includegraphics[width=\columnwidth]{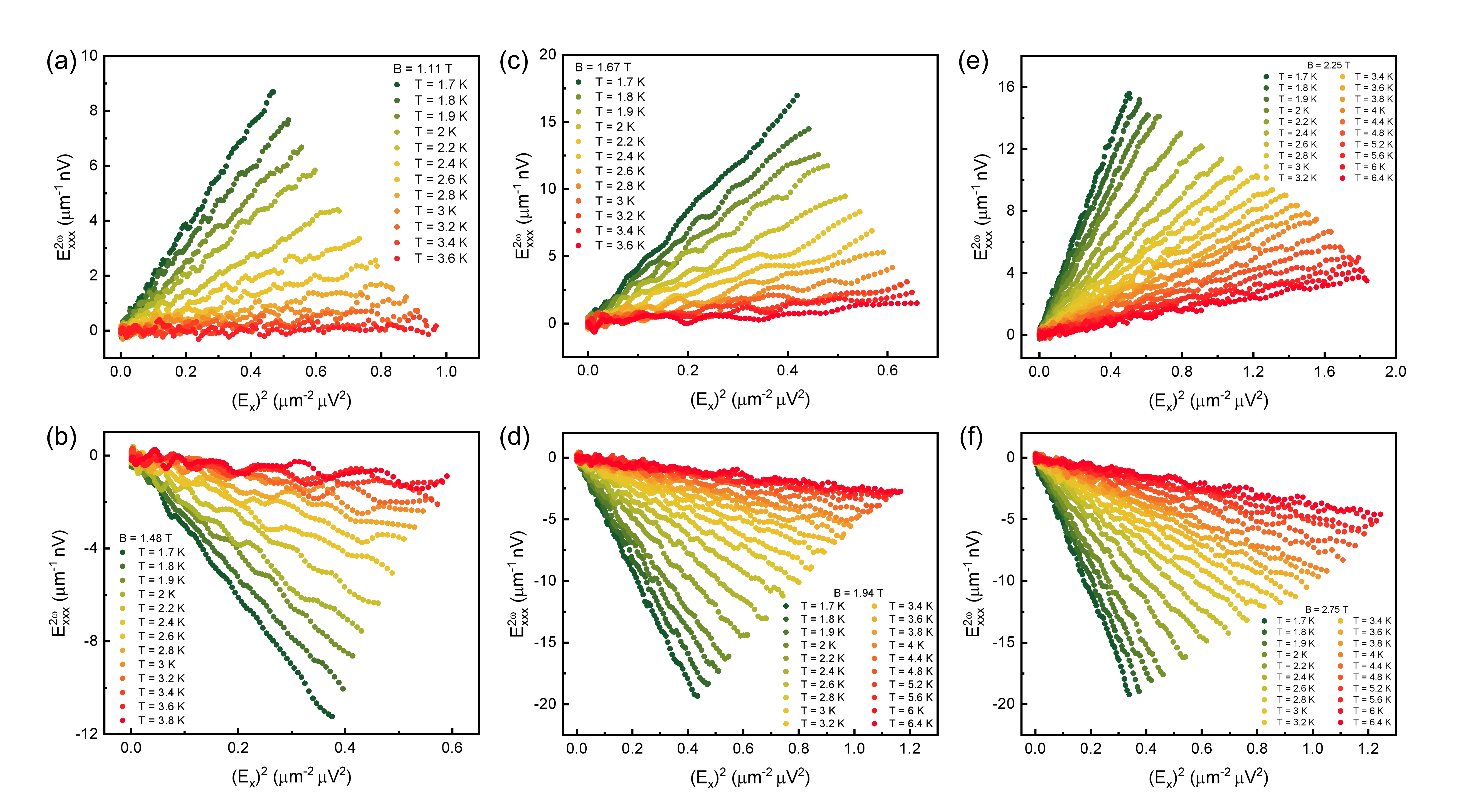}
\caption{Temperature-dependent linear behavior of the second-order longitudinal response.
$E_{xxx}^{2\omega}$ versus $(E_x)^2$ curves, measured at six magnetic fields corresponding to the second-order quantum oscillation peaks and valleys, demonstrate linear dependence on $E_x^2$.
The magnitude of the linear slopes decreases upon increasing temperature, indicating suppression of the second-order longitudinal nonlinear response at elevated temperatures.
The data in Figs.~\ref{fig:S10} and~\ref{fig:S12} are acquired simultaneously.}
\label{fig:S10}
\end{figure}

\begin{figure}[htbp]
{\raggedright\large\bfseries SM Figure~\ref*{fig:S11}\par}
\centering
\includegraphics[width=\columnwidth]{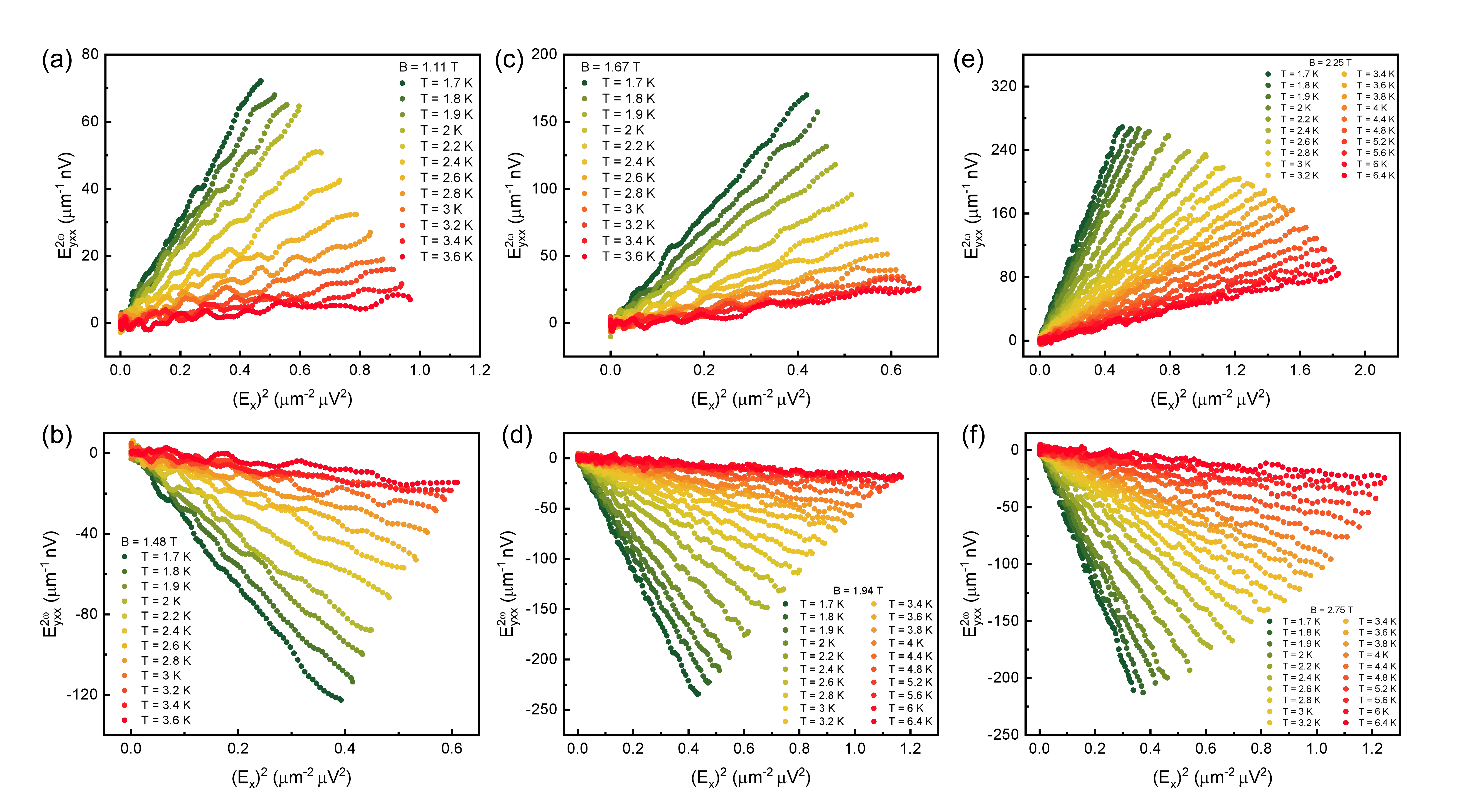}
\caption{Temperature-dependent linear behavior of the second-order transverse response.
At relatively low magnetic fields, the peaks and valleys of $V_{xxx}^{2\omega}$ and $V_{yxx}^{2\omega}$ occur at identical $B$.
Hence, the data in this figure were collected simultaneously with those in Fig.~\ref{fig:S10}.
The $E_{yxx}^{2\omega}$ also exhibits a linear dependence on $E_x^2$, and the corresponding slope magnitude decreases with increasing temperature.
In addition, the amplitude of $E_{yxx}^{2\omega}$ is substantially larger than $E_{xxx}^{2\omega}$.}
\label{fig:S11}
\end{figure}

\begin{figure}[htbp]
{\raggedright\large\bfseries SM Figure~\ref*{fig:S12}\par}
\centering
\includegraphics[width=0.333\columnwidth]{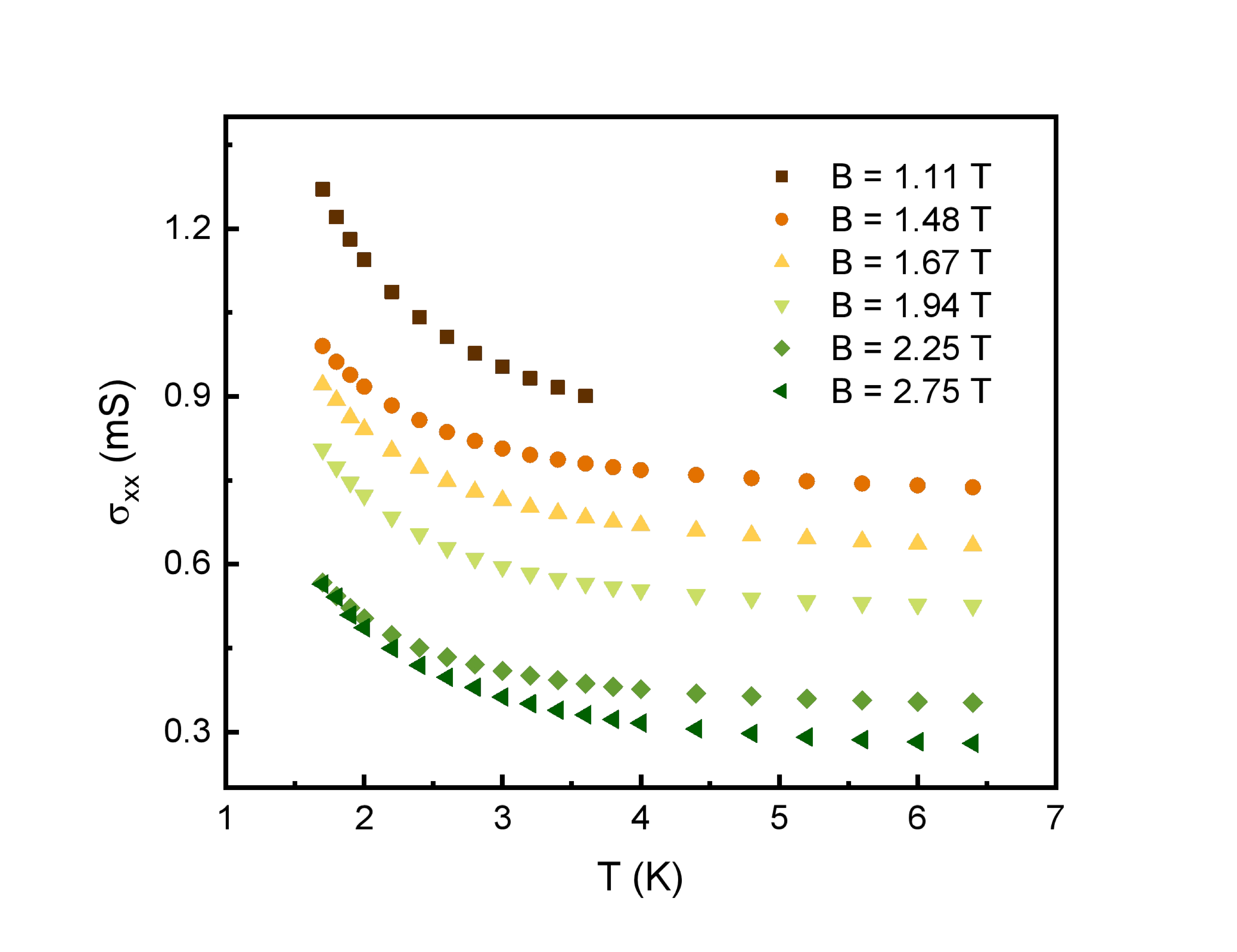}
\caption{Temperature dependence of the longitudinal conductivity at different magnetic fields.
The six magnetic fields adopted here are as defined in the preceding discussion.}
\label{fig:S12}
\end{figure}

\begin{figure}[htbp]
{\raggedright\large\bfseries SM Figure~\ref*{fig:S13}\par}
\centering
\includegraphics[width=\columnwidth]{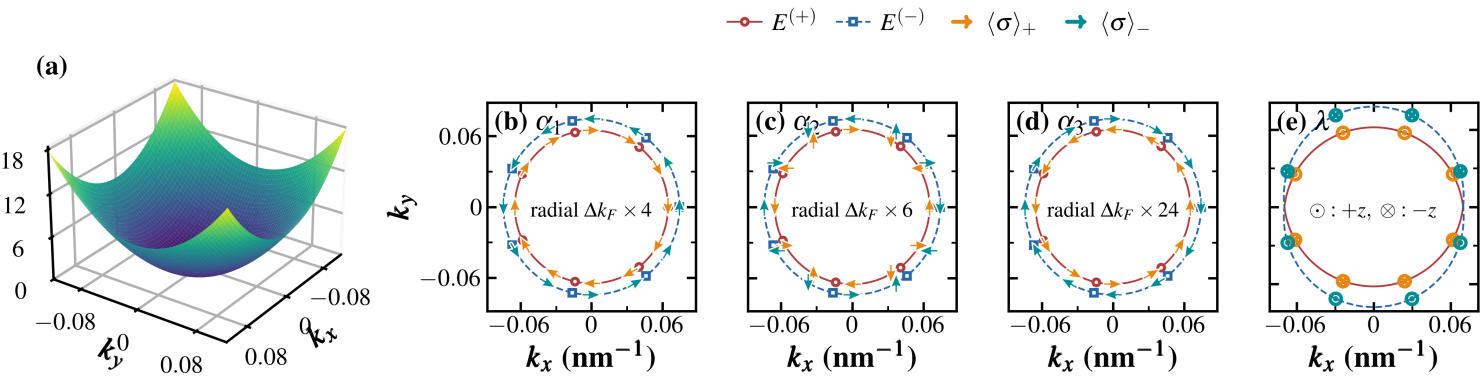}
\caption{Band dispersion and spin texture on the Fermi surface.
(a) 3D band dispersion of the 2DHG system over $k_x$--$k_y$ momentum plane.
(b--e) Fermi-surface spin texture for parameters $\alpha_1$, $\alpha_2$, $\alpha_3$, and $\lambda$.
Red circles and blue squares denote $E_+$ and $E_-$, respectively.
Orange and cyan arrows present the spin expectation values $\expval{\sigma}_+$ and $\expval{\sigma}_-$.
The radial Fermi wavevector shift $\Delta k_{\text{F}}$ in each panel is scaled by the indicated factor.
In panel (e), symbols $\odot$ and $\otimes$ mark the $+z$ and $-z$ spin directions, respectively.}
\label{fig:S13}
\end{figure}

Same as the linear response, there is no configuration dependence in the results of second-order oscillations.
As shown in Fig.~\ref{fig:S6}(a), the Hall bar contacts are labeled, with a constant low-frequency voltage applied from S to D.
There are two configurations for measuring $V_{xxx}^{2\omega}$.
One is from contact 1 to 5 in Fig.~\ref{fig:S6}(a) and the other is from 2 to 6.
As shown in Fig.~\ref{fig:S6}(b), these two traces of $V_{xxx}^{2\omega}$ are almost overlapped.
The measured $V_{xxx}^{2\omega}$ changes sign when the wiring is reversed (from 5 to 1 or from 6 to 2).
Similarly, the configuration independence is also observed for $V_{yxx}^{2\omega}$ [Fig.~\ref{fig:S6}(c)].

\section{Ruling out other origins for nonlinear response}
\label{sec:S4}
\subsection{Accidental contact junctions}
\label{subsec:S4A}
The presence of a contact diode at the electrode/2DHG interface can give rise to rectification.
However, such extrinsic spurious signals are closely tied to the contact electrodes and can be verified via measurements using varied electrode configurations.
We performed quasi-DC IV measurements between different terminals of the Hall bar to rule out the contact diode effect.
The observed linear current--voltage dependence in the whole bias range [Figs.~\ref{fig:S7}(b--e)] demonstrates that no rectification from contact diodes occurs at the electrode-sample interface.

The linear I-V characteristic persists across the entire measured magnetic field range [Fig.~\ref{fig:S7}(f)], ruling out magnetic-field-induced rectification originating from contact diodes.

\subsection{Second-order signal phase acquisition via lock-in detection}
\label{subsec:S4B}
The second-order voltages are detected by demodulating at $2\omega$.
For the current $I(t)=I_\omega\sin\omega t$, where $I_\omega$ is the peak amplitude, a quasistatic quadratic response contains $I^2(t)=I_\omega^2[1-\cos(2\omega t)]/2$.
Its allocation between the lock-in in-phase ($X$) and quadrature ($Y$) outputs depends on the reference phase chosen at $2\omega$.
With our phase setting, the measured second-order signal appears predominantly in $Y$, with negligible $X$ (Fig.~\ref{fig:S8}).
This channel assignment is consistent with second-order detection; the contact tests above provide the independent check against contact rectification.

As a control, the first-order longitudinal and transverse signals $V_{xx}$ and $V_{xy}$ behave as purely resistive responses, both appearing in the $X$ component of the lock-in with no measurable $Y$ component, which confirms that the quadrature output is not a spurious artifact.

\subsection{Exclusion of thermoelectric effects induced by Joule heating}
\label{subsec:S4C}
In transport experiments, even without an external heater, current-induced Joule heating can produce a temperature gradient ($\Delta T$) across the Hall bar device, which gives rise to thermoelectric voltage ($V_{\mathrm{thermal}}$).
Under an applied magnetic field, both the magneto-Seebeck effect ($V_{\mathrm{thermal}}$ parallel to $\Delta T$ direction) and the Nernst effect ($V_{\mathrm{thermal}}$ transverse to $\Delta T$ direction) may emerge, and these thermoelectric contributions can also behave as second-order nonlinear signals scaling as $V_{\mathrm{thermal}}\propto\Delta T\propto I_\omega^2R$ ($V_{\mathrm{thermal}}$ is the thermoelectric voltage, $\Delta T$ is the temperature gradient, $I_\omega$ is the fundamental current and $R$ is the sample resistance).
In our experiments, although the second-order longitudinal voltage exhibits even-in-$B$ symmetry and the second-order transverse voltage shows odd-in-$B$ symmetry, which formally agrees with the symmetry of thermally induced Seebeck and Nernst effects, thermal contributions can be excluded from our observations.

\noindent\textbf{(i) Magnitude estimation of Joule-heating induced second-order thermal voltages}

Our Hall bar has no dedicated local heater.
Measurements are performed at a bath temperature $T=1.7\ \mathrm{K}$ with excitation frequency $f=17.77\ \mathrm{Hz}$.

We consider a limiting case: $I_\omega=100\,\mathrm{nA}$, maximum sheet resistance $\rho_{xx}=1600\ \Omega/\square$.
That is, $R_{xx}=\rho_{xx}\cdot L/W=9136\,\Omega$.
Hence, the time averaged Joule power dissipated in the sample $P=I_\omega^2R=0.0914\,\mathrm{nW}$.

Under low-temperature conditions with sub-nW-level power dissipation, the temperature difference $\Delta T$ is about 0.1--1 mK in the low-frequency range~\cite{Leturcq2001a}.

From references on p-type Ge/SiGe 2DHG, at $T=1.7\ \mathrm{K}$ (above the phonon-drag crossover of about 0.6 K), the Seebeck coefficient at extended-state peaks reaches $S_{xx}=80\ \mu\mathrm{V/K}$~\cite{Possanzini2003a,Liu2020a}.
The second-order longitudinal thermal voltage is therefore estimated as $V_{th,xxx}^{2\omega}=S_{xx}\,\Delta T=8$--80 nV.

For the transverse channel, the Nernst coefficient $S_{xy}$ is about $40\ \mu\mathrm{V/K}$ at 1.7 K~\cite{Liu2020a}, and thus $V_{th,yxx}^{2\omega}$ is about 4--40 nV.

It can be seen that both $V_{th,xxx}^{2\omega}$ and $V_{th,yxx}^{2\omega}$ are on the order of nV, much smaller than the second-order signals of several microvolts that we measured.
Even when contact hot-spot enhancement is considered, the second-order thermal voltages are limited to the tens of nanovolt range and cannot fully account for our experimentally observed signal amplitudes.

\noindent\textbf{(ii) Correlation between $\rho_{xx}$ peaks and second-order signals}

As marked by the red vertical dashed lines in Figs.~1(b)--1(d) of the main text, the thermally induced second-order signals should show maximum values at the magnetic fields where $\rho_{xx}$ reaches peaks, since the Seebeck and Nernst coefficients are maximized at the peaks of longitudinal resistivity.
However, both measured $R_{xxx}^{2\omega}$ and $R_{yxx}^{2\omega}$ are nearly zero at these positions, which conflicts with the expected behavior of thermal signals.

\subsection{Frequency dependence of nonlinear transport response}
\label{subsec:S4D}
The measured transport lifetime $\tau_{\text{t}}=25.5\ \mathrm{ps}$ places the experiment in the quasistatic regime.
At the main frequency $f=17.77\ \mathrm{Hz}$, $\omega=2\pi f=111.65\ \mathrm{s}^{-1}$ gives $2\omega\tau_{\text{t}}=5.69\times10^{-9}$.
Even at $f=777\ \mathrm{Hz}$, $2\omega\tau_{\text{t}}=2.49\times10^{-7}$.
Momentum relaxation is therefore much faster than both the fundamental and second-order time scales.
The nearly overlapping traces in Fig.~\ref{fig:S9} support a frequency-independent transport coefficient over the measured range.
The second-order signal appears at $2f$, i.e., 35.54 Hz for the main drive.
The ideal clean response in \ref{sec:S9} and~\ref{sec:S6} is evaluated separately with its own dynamics.

\section{Temperature dependence of the nonlinear response}
\label{sec:S5}
In Figs.~\ref{fig:S10} and~\ref{fig:S11}, we show the measured second-order electric-field response $E_{xxx}^{2\omega}$ and $E_{yxx}^{2\omega}$ plotted as functions of $E_x^2$ for several fixed magnetic fields selected as the peaks and valleys of the nonlinear oscillation.
The data are acquired at a series of temperatures ranging from 1.7 K to 6.4 K.
Since the second-order nonlinear effect theoretically scales quadratically with the first-order electric field, $E_{xxx}^{2\omega}$ and $E_{yxx}^{2\omega}$ are expected to exhibit a linear dependence when plotted against $E_x^2$.
For each $B$, the nonlinear response decreases monotonically with rising temperature.
At the highest temperature in each panel, the slope eventually reaches saturation.
 The linear longitudinal conductivity, measured simultaneously at the same magnetic fields, is shown in Fig.~\ref{fig:S12}.
This quadratic scaling is established microscopically in \ref{sec:S6}.

\section{Quantum kinetic theory of finite-field second-order transport}
\label{sec:S6}
The perpendicular magnetic field enters both orbital motion and the Zeeman term.
Since $[\pi_X,\pi_Y]=ie\hbar B$, the exact momentum balance is:

\begin{equation}\label{eq:S17}
\begin{aligned}
\dv{\expval{\pi_X}}{t} &=eE_X+eB\expval{v_Y}-\expval{\pdv{V_{\text{dis}}}{X}}, \\
\dv{\expval{\pi_Y}}{t} &=eE_Y-eB\expval{v_X}-\expval{\pdv{V_{\text{dis}}}{Y}}.
\end{aligned}
\end{equation}

Here $v_a=(\mathrm{i}/\hbar)[H_0,r_a]$ is the full velocity and $j_a=pe\expval{v_a}$.
In a spatially uniform, time-independent clean state both momentum derivatives vanish, giving:

\begin{equation}\label{eq:S18}
j_X=\frac{pe}{B}E_Y, j_Y=-\frac{pe}{B}E_X, \chi_{XXX}=\chi_{YXX}=0.
\end{equation}

This result holds for arbitrary $\lambda$ and $\alpha_3$ with the full orbital field retained; at finite frequency the clean longitudinal and transverse responses begin at order $\mathrm{i}\omega$ and $\omega^2$ and vanish as $\omega \to 0$.
With impurities present, the time-independent second-order current obeys:

\begin{equation}\label{eq:S24}
j_X^{(2)}=-\frac{p}{B}\expval{\pdv{V_{\text{dis}}}{Y}}^{(2)}, j_Y^{(2)}=\frac{p}{B}\expval{\pdv{V_{\text{dis}}}{X}}^{(2)}.
\end{equation}

The nonlinear impurity force thus permits quasistatic transport; its magnitude requires the disorder-dressed occupations and scattering matrix elements constructed below.
The exact zero conditions in \ref{sec:S7} still apply when either spin-orbit interaction is absent.

We now supply these ingredients from a disorder-averaged quantum kinetic equation (QKE).
The Hamiltonian and response conventions are those of \ref{sec:S9}.
At finite $B$ the clean Hamiltonian $H_c(B)$ is diagonalized in the Landau-level (LL) oscillator basis with magnetic length $\ell_B=\sqrt{\hbar/(e|B|)}$, and a cutoff $N$ is increased until the occupied spectrum, matrix elements and response converge.
The formulas retain generic in-plane indices and therefore apply to all tensor components.

\subsection{Disorder statistics and matrix elements}
\label{subsec:S6A}
Impurities form a homogeneous Poisson process of areal density $n_i$ with the mean-subtracted Thomas-Fermi potential of \ref{sec:S9}.
The connected cumulants of order $r\geq 2$ are:

\begin{equation}\label{eq:T13}
\left\langle \prod_{j = 1}^rV_{\bm{q}_j} \right\rangle_{\text{c}} = (2\pi)^2n_i\,\delta^{(2)}\left(\sum_{j = 1}^r\bm{q}_j \right)\prod_{j = 1}^ru_{\text{TF}}\left(\bm{q}_j \right).
\end{equation}

The second cumulant supplies the leading symmetric collision kernel and the third the conventional non-Gaussian skew contribution; mean subtraction removes the first cumulant while preserving these.
Disorder matrix elements $V_{lm}$ between complete LL states $l=(\nu,K)$ follow from the Fourier potential and the internal spinor-orbital form factors, so a scalar impurity becomes pseudospin-sensitive through the mixed LL eigenvectors.

\subsection{Disorder-averaged quantum kinetic equation}
\label{subsec:S6B}
Decomposing the realization density matrix as $f_V=f+g_V$ with $\langle g_V\rangle_{\text{dis}}=0$, the averaged Liouville equation closes at Born order into a collision operator $J_E[f]$.
Organizing the electric-field expansion gives:

\begin{equation}\label{eq:T17}
\pdv{f}{t} + \frac{\mathrm{i}}{\hbar}[H_c,f] + J_E[f] = \sum_bE_b(t)D_b[f],\quad D_b[f] = \frac{\mathrm{i}e}{\hbar}[r_b,f].
\end{equation}

$D_b$ is the driving operator per unit field.
Within the Born contribution the zero-, one- and two-field kernels are:

\begin{equation}\label{eq:T19}
\begin{aligned}
J^{(0)}(\Omega)[f] &= \frac{1}{\hbar^2}\left\langle \left[V_{\text{dis}},R_\Omega[V_{\text{dis}},f] \right] \right\rangle_{\text{dis}}, \\
J_b^{(1)}(\Omega;\Omega - \omega)[f] &= \frac{1}{\hbar^2}\left\langle \left[V_{\text{dis}},R_\Omega D_bR_{\Omega - \omega}[V_{\text{dis}},f] \right] \right\rangle_{\text{dis}}, \\
J_{bc}^{(2)}(2\omega;0)[f] &= \frac{1}{2\hbar^2}\left\langle \left[V_{\text{dis}},R_{2\omega}\left(D_bR_\omega D_c + D_cR_\omega D_b \right)R_0[V_{\text{dis}},f] \right] \right\rangle_{\text{dis}}.
\end{aligned}
\end{equation}

where $R_\Omega$ is the clean retarded propagation superoperator and adjacent superoperators act from right to left.
The field enters the propagator, so it modifies scattering as well as the average distribution~\cite{Xiao2019a,BurgosAtencia2022a,Mehraeen2024a}.
Defining:

\begin{equation}\label{eq:T22}
L_\Omega[f] = -\mathrm{i}\Omega f + \frac{\mathrm{i}}{\hbar}[H_c,f] + J^{(0)}(\Omega)[f].
\end{equation}

the linear component obeys $L_\omega[f_b^{(1)}]=D_b[f_0]-J_b^{(1)}(\omega;0)[f_0]$, and the second-order component obeys:

\begin{equation}\label{eq:T24}
\begin{aligned}
L_{2\omega}\left[f_{bc}^{(2)} \right] &= \frac{1}{2}\left(D_b\left[f_c^{(1)} \right] + D_c\left[f_b^{(1)} \right] \right) \\
&\quad - \frac{1}{2}\left(J_b^{(1)}(2\omega;\omega)\left[f_c^{(1)} \right] + J_c^{(1)}(2\omega;\omega)\left[f_b^{(1)} \right] \right) - J_{bc}^{(2)}(2\omega;0)\left[f_0 \right].
\end{aligned}
\end{equation}

The second-order source has three origins: a second electric driving of the linear response, field-corrected scattering acting on that response, and quadratic scattering acting on equilibrium.
Equilibrium $f_0$ obeys $(\mathrm{i}/\hbar)[H_c,f_0]+J^{(0)}(0)[f_0]=0$ with $\operatorname{Tr}f_0=pS$ fixing $\mu(B)$; the collision kernel conserves particle number, and the response is computed with $\operatorname{Tr}f_b^{(1)}=\operatorname{Tr}f_{bc}^{(2)}=0$.

\subsection{Conductivity functional}
\label{subsec:S6C}
For scalar disorder in the length gauge the physical current is $j_a=(e/S)\operatorname{Tr}(v_af)$, so the quadratic conductivity is the trace:

\begin{equation}\label{eq:T27}
\begin{aligned}
\chi_{abc} &= \frac{e}{2S}\operatorname{Tr}\left[v_aL_{2\omega}^{-1}\left(D_b - J_b^{(1)}(2\omega;\omega) \right)L_\omega^{-1}\left(D_c - J_c^{(1)}(\omega;0) \right)f_0 \right] \\
&+ \frac{e}{2S}\operatorname{Tr}\left[v_aL_{2\omega}^{-1}\left(D_c - J_c^{(1)}(2\omega;\omega) \right)L_\omega^{-1}\left(D_b - J_b^{(1)}(\omega;0) \right)f_0 \right] \\
&- \frac{e}{S}\operatorname{Tr}\left[v_aL_{2\omega}^{-1}J_{bc}^{(2)}(2\omega;0)f_0 \right].
\end{aligned}
\end{equation}

This includes the distribution and coherence corrections consistently; the inverses are applied by solving linear systems, and after the disorder average restores magnetic-translation invariance $S^{-1}\operatorname{Tr}$ becomes $(2\pi\ell_B^2)^{-1}\operatorname{tr}$ over the internal LL space.
Eliminating interlevel coherences by block projection reproduces semiclassical transport: the current carried by the eliminated coherence yields the anomalous and side-jump velocities, while the feedback renormalizes the population collision operator~\cite{Xiao2019a,BurgosAtencia2022a}.

\subsection{Coordinate shifts and side-jump transport}
\label{subsec:S6D}
In the nondegenerate quasiparticle limit the gauge-invariant displacement of a scattering event $m \to l$ is~\cite{Sinitsyn2006a}:

\begin{equation}\label{eq:T32}
\delta\bm{r}_{lm} = \bm{a}_l - \bm{a}_m - \left(\nabla_{\bm{k}_l} + \nabla_{\bm{k}_m} \right)\arg V_{lm}.
\end{equation}

with $\bm{a}_l=\mathrm{i}\braket{u_l}{\nabla_{\bm{k}_l} u_l}$ the Berry connection.
The expression is invariant under arbitrary spinor rephasing, and for small transferred momentum $\mathbf{q}$ it reduces to $\boldsymbol{\Omega}_s\times\mathbf{q}$.
The field does work $e\bm{E}\cdot\delta\bm{r}$ during the displacement, shifting the energy-conservation condition; expanding the rate gives the side-jump velocity and the accompanying anomalous equilibrium source:

\begin{equation}\label{eq:T37}
\begin{aligned}
v_{m,a}^{\text{sj}} &= \sum_lW_{lm}^S\delta r_{lm,a}, \\
\left(C_b^{(1),r}f_0 \right)_m &= - \frac{2\pi e}{\hbar}\sum_l\langle\left| V_{lm} \right|^2\rangle_{\text{dis}}\delta r_{lm,b}\delta'\left(\varepsilon_l - \varepsilon_m \right)\left[f_{\text{FD}}\left(\varepsilon_m \right) - f_{\text{FD}}\left(\varepsilon_l \right) \right] \\
&= - ef_{\text{FD}}'\left(\varepsilon_m \right)v_{m,b}^{\text{sj}}.
\end{aligned}
\end{equation}

The last equality uses $x\delta'(x)=-\delta(x)$.
Driving the ordinary and anomalous populations once more yields the leading side-jump conductivity:

\begin{equation}\label{eq:T40}
\chi_{abc}^{\text{sj},\text{lead}} = \frac{e}{S}\sum_m\left[v_{m,a}^{\text{sj}}n_{m;bc}^{(2),\text{ord}} + v_{m,a}n_{m;bc}^{(2),\text{ad}} \right].
\end{equation}

the two terms being charge transported during a displacement and charge transported by the resulting anomalous population.
Field corrections to the rate and displacement, and the virtual-interband modification of the scattering amplitude, add further $E^2$ terms of the same structure; the amplitude correction annihilates equilibrium and acts only on the anisotropic first-order population~\cite{Xiao2019a}.

\subsection{Poisson skew scattering}
\label{subsec:S6E}
Skew scattering is the asymmetry between the $m \to l$ and $l \to m$ transition probabilities, and requires the phase of a scattering loop.
Interference of the first and second Born amplitudes gives the antisymmetric third-cumulant rate:

\begin{equation}\label{eq:T48}
W_{lm}^{A,[3]} = - \frac{4\pi^2}{\hbar}\delta\left(\varepsilon_l - \varepsilon_m \right)\sum_n\delta\left(\varepsilon_l - \varepsilon_n \right)\operatorname{Im}\langle V_{lm}V_{mn}V_{nl}\rangle_{\text{c}}.
\end{equation}

For Poisson disorder the connected loop survives mean subtraction; in the Bloch representation its imaginary part is the spin handedness:

\begin{equation}\label{eq:T50}
\operatorname{Im}\left[\braket{u_l}{u_m}\braket{u_m}{u_n}\braket{u_n}{u_l} \right] = \frac{s_ls_ms_n}{4}\widehat{\bm{d}}_{\bm{k}_l} \cdot \left(\widehat{\bm{d}}_{\bm{k}_m} \times \widehat{\bm{d}}_{\bm{k}_n} \right).
\end{equation}

which is finite only when both spin-orbit terms supply in-plane and out-of-plane texture.
At finite $B$ the same cumulant is evaluated with LL form factors and the magnetic-translation phase.
The antisymmetric operator $(C^An)_m=\sum_lW_{lm}^An_l$ conserves particle number and annihilates equilibrium; retaining first order in $C^A$, the skew populations and current are:

\begin{equation}\label{eq:T52}
\begin{aligned}
L_\omega^Sn_b^{(1),\text{sk}} &= - C^An_b^{(1),\text{ord}}, \\
L_{2\omega}^Sn_{bc}^{(2),\text{sk}} &= \frac{1}{2}\left(D_bn_c^{(1),\text{sk}} + D_cn_b^{(1),\text{sk}} \right) - C^An_{bc}^{(2),\text{ord}}, \\
\chi_{abc}^{\text{sk}} &= \frac{e}{S}\sum_mv_{m,a}n_{m;bc}^{(2),\text{sk}}.
\end{aligned}
\end{equation}

the two second-order terms applying the second drive after skew scattering and skew scattering after the second-order distribution.
Gaussian disorder has a vanishing third cumulant but supports antisymmetric rates at fourth order; each stated truncation is applied consistently to the spectrum, collision operator and current vertex~\cite{Sinitsyn2007a,Du2019a}.

\subsection{Fermi-surface selection and energy derivatives}
\label{subsec:S6F}
Occupation factors enter every channel through the same driven density matrix.
The population source is concentrated in the thermal window around $\mu$, whereas the coherence source carries an interband occupation difference; eliminating the latter identifies the Berry-curvature velocity and gives the Fermi-surface response:

\begin{equation}\label{eq:T56}
\chi_{abc}^{\text{B}} = \frac{e^3}{2\hbar}\sum_s\int \tau_{\omega,s\bm{k}}\left(\Omega_{ab,s}v_{s\bm{k},c} + \Omega_{ac,s}v_{s\bm{k},b} \right)f_{\text{FD}}'\left(\varepsilon_{s\bm{k}} \right)\,\frac{\dd[2]{k}}{(2\pi)^2}.
\end{equation}

with $\tau_\Omega=\tau/(1-\mathrm{i}\Omega\tau)$.
In a relaxation-time reduction the second electric action generates two occupation derivatives, and integrating by parts casts the ordinary conductivity into a Fermi-window form:

\begin{equation}\label{eq:T59}
\begin{aligned}
\chi_{abc}^{\text{ord}} &= \int \left[K_{abc}^{(1)}(\epsilon)f_{\text{FD}}'(\epsilon) + K_{abc}^{(2)}(\epsilon)f_{\text{FD}}''(\epsilon) \right]\,\dd{\epsilon} \\
&= \int \left[- f_{\text{FD}}'(\epsilon) \right]\left[- K_{abc}^{(1)}(\epsilon) + \pdv{K_{abc}^{(2)}(\epsilon)}{\epsilon} \right]\,\dd{\epsilon}, \\
\chi_{abc}^{\text{ord}}(T = 0) &= - K_{abc}^{(1)}(\mu) + \left.\pdv{K_{abc}^{(2)}(\epsilon)}{\epsilon} \right|_{\epsilon = \mu}.
\end{aligned}
\end{equation}

At $T=0$ this is $-K_{abc}^{(1)}(\mu)+\left.\pdv*{K_{abc}^{(2)}}{\epsilon}\right|_{\epsilon=\mu}$: the QKE occupation derivative becomes the energy derivative of a transport weight at the Fermi level.
The same derivatives act on the full energy-dependent integrand of the side-jump and skew terms, not only on the Fermi function, and the contour measure $\dd{\ell_{\bm{k}}}/[(2\pi)^2\hbar|\bm{v}_{s\bm{k}}|]$ shows how contour shape, velocity and spin-dependent scattering are weighted together.
At finite $B$ these energy selections are implemented with LL spectral matrices and their energy dependence.

\subsection{Quasistatic limit and comparison with experiment}
\label{subsec:S6G}
The disorder-broadened spectrum is described by a retarded Green matrix and spectral matrix $A(\epsilon)$, with $f_0=\int f_{\text{FD}}(\epsilon)A(\epsilon)\,\dd{\epsilon}$ and $p$ fixed by $\operatorname{tr}A$; a self-consistent Born self-energy using the same correlator as the collision kernel sets the spectral width.
For the experimental $\tau_{\text{t}}=25.5\ \text{ps}$ and $f_d=17.77\ \text{Hz}$, $2\omega\tau_{\text{t}}=5.69\times10^{-9}$ ($2.49\times10^{-7}$ at 777 Hz), justifying the quasistatic limit.
Rotating to device axes and inverting the constitutive relation for a current-driven measurement with no applied second-order current gives:

\begin{equation}\label{eq:T66}
\rho_{abc}^{(2)}(2\omega;\omega,\omega) = - \sum_{a',b',c'}\rho_{aa'}(2\omega)\,\chi_{a'b'c'}(2\omega;\omega,\omega)\,\rho_{b'b}(\omega)\rho_{c'c}(\omega).
\end{equation}

Sample dimensions convert sheet current and electric field into applied current and measured voltage, with the Fourier-amplitude convention of \ref{sec:S9}.
This closes the calculation from the LL Hamiltonian and impurity statistics to the measured second-order signal~\cite{Du2021a,Mehraeen2024a}, and provides the microscopic basis for the quadratic scaling and temperature dependence reported in \ref{sec:S5}.

\section{Symmetry analysis and the eight switching configurations}
\label{sec:S7}
\subsection{Exact zero conditions}
\label{subsec:S7A}
When $\lambda=0$, the twofold rotation $C_{2z}$ reverses both in-plane momenta and pseudospins, while leaving $B$ and $\sigma_z$ unchanged.
The cubic Rashba term is invariant because both its momentum and pseudospin factors change sign.
The radial TF potential and homogeneous Poisson ensemble preserve the same rotation.
Hence:

\begin{equation}\label{eq:S25}
j[-E]=-j[E], \chi_{abc}=-\chi_{abc}=0 (a,b,c\in{X,Y}).
\end{equation}
This excludes all in-plane second-order conductivities at any frequency and perpendicular field.
When $\alpha_3=0$, the remaining uniform $\lambda$ term can be removed exactly by:

\begin{equation}\label{eq:S26}
U_\lambda=\exp(-\frac{\mathrm{i}m^*\lambda Y\sigma_z}{\hbar^2}), U_\lambda^\dagger\pi_YU_\lambda=\pi_Y-\frac{m^*\lambda}{\hbar}\sigma_z,
\end{equation}
\begin{equation}\label{eq:S27}
U_\lambda^\dagger H_0U_\lambda=\frac{\pi_X^2+\pi_Y^2}{2m^*}+\frac{g_z\mu_{\text{B}}B_z}{2}\sigma_z+V_{\text{dis}}-\frac{m^*\lambda^2}{2\hbar^2}.
\end{equation}
The electric coupling is unchanged, and the physical velocities transform as:

\begin{equation}\label{eq:S28}
\begin{aligned}
U_\lambda^\dagger v_XU_\lambda &=\frac{\pi_X}{m^*}, \\
U_\lambda^\dagger v_YU_\lambda &=\frac{1}{m^*}(\pi_Y-\frac{m^*\lambda}{\hbar}\sigma_z)+\frac{\lambda}{\hbar}\sigma_z=\frac{\pi_Y}{m^*}.
\end{aligned}
\end{equation}
At fixed $p$, the constant energy shift is absorbed into the chemical potential.
The charge response therefore maps to the rotation-symmetric parabolic model and has the same exact second-order zero.

\subsection{Mirror symmetry and field parity}
\label{subsec:S7B}
The preserved mirror $M_Y$ acts as:

\begin{equation}\label{eq:S29}
\begin{aligned}
&(\pi_X,\pi_Y)\mapsto(\pi_X,-\pi_Y), (\sigma_X,\sigma_Y,\sigma_z)\mapsto(-\sigma_X,\sigma_Y,-\sigma_z), \\
&B\mapsto-B, (E_X,E_Y)\mapsto(E_X,-E_Y), (j_X,j_Y)\mapsto(j_X,-j_Y).
\end{aligned}
\end{equation}
Both spin-orbit terms are invariant under this mapping, giving:

\begin{equation}\label{eq:S30}
\chi_{XXX}(B)=\chi_{XXX}(-B), \chi_{YXX}(B)=-\chi_{YXX}(-B), \chi_{YXX}(0)=0.
\end{equation}
These unitary-symmetry identities hold separately for the real and imaginary parts.
More generally, a tensor component is even or odd in $B$ when it contains an even or odd number of $Y$ indices.
The same rule applies to the second-order resistivity in \ref{sec:S10} because both current and electric field are polar vectors.

\begin{table}[h]
\centering
\caption{Second-order conductivity for the eight switching configurations at finite frequency.
Each entry lists $\chi_{XXX}, \chi_{YXX}$.
``May be nonzero'' follows from the clean response in \ref{sec:S9} and~\ref{sec:S6}; ``allowed'' denotes a symmetry-allowed disorder-averaged coefficient whose magnitude requires a scattering calculation.}
\label{tab:S1}
\begin{tabular}{cccccc}
\hline\hline
Case & $\lambda$ & Cubic RSOI & $V_{\text{dis}}$ & $B=0$ & $B\neq0$ \\
\hline
1 & Off & Off & Off & 0, 0 & 0, 0 \\
2 & Off & Off & On  & 0, 0 & 0, 0 \\
3 & Off & On  & Off & 0, 0 & 0, 0 \\
4 & Off & On  & On  & 0, 0 & 0, 0 \\
5 & On  & Off & Off & 0, 0 & 0, 0 \\
6 & On  & Off & On  & 0, 0 & 0, 0 \\
7 & On  & On  & Off & (May be nonzero, 0) & Both can be nonzero \\
8 & On  & On  & On  & (Allowed, 0) & Both allowed \\
\hline\hline
\end{tabular}
\end{table}

The six zero rows hold at every frequency.
In case 7, the regular zero-frequency contribution vanishes at $B=0$, and the uniform time-independent response vanishes exactly at fixed $B\neq0$.
Finite-frequency response can remain nonzero.
In case 8, impurities permit quasistatic transport consistent with the mirror constraints.
Special parameter or occupation cancellations can still give zero for an allowed coefficient.

\subsection{Spin texture}
\label{subsec:S7C}

In Fig.~\ref{fig:S13}, $k_x,k_y$ label the fixed crystal axes $X,Y$.
Table~\ref{tab:S1} retains the $\alpha_3$ and $\lambda$ terms; panels (b) and (c) illustrate additional spin-orbit terms for comparison.

\section{Origin of the linear spin-orbit interaction}
\label{sec:S8}

We describe the term $H_\lambda=\lambda k_Y\sigma_z$ as lateral-asymmetry-induced spin-orbit interaction (LA-SOI), where $\lambda$ is the coupling coefficient and $\sigma_z$ is the Pauli matrix acting on the lowest heavy-hole doublet.
We use crystal axes $X\parallel[100]$, $Y\parallel[010]$, and $z\parallel[001]$, with $k_X$ and $k_Y$ denoting in-plane wave vector components.
Two microscopic mechanisms contribute to this term in the strained $\mathrm{Ge}/\mathrm{Si}_{0.2}\mathrm{Ge}_{0.8}$ quantum well.

Nonuniform stress near crosshatch features and structural steps produces gradients of anisotropic and shear strain.
The position-dependent Bir-Pikus coupling combines with momentum-dependent Luttinger-Kohn mixing through virtual light-hole states.
Because momentum operators act on the spatially varying strain, eliminating these states generates a term linear in wave vector~\cite{Abadillo-Uriel2023a}.
In the single-gap approximation, its contribution $\lambda_{\text{strain}}$ is:

\begin{equation}\label{eq:LA1}
\lambda_{\text{strain}}=-\frac{\hbar^2}{2m_0\Delta_{\text{LH}}}\left[3b_v\gamma_3\pdv{(\epsilon_{XX}-\epsilon_{YY})}{X}+2\sqrt{3}d_v\left(\gamma_3\pdv{\epsilon_{Xz}}{z}+\gamma_2\pdv{\epsilon_{XY}}{Y}\right)\right].
\end{equation}

Here $\epsilon_{ij}$ is the dimensionless strain tensor, $b_v$ and $d_v$ are the uniaxial and shear deformation potentials, $\gamma_2$ and $\gamma_3$ are Luttinger parameters, $\Delta_{\text{LH}}$ is the light-hole/heavy-hole energy separation, $m_0$ is the free-electron mass, and $\hbar$ is the reduced Planck constant.
Thus the anisotropic and shear gradients generate an out-of-plane pseudospin field that reverses with $k_Y$.

A smooth static lateral potential energy $U$ supplies a second contribution.
Momentum-dependent heavy-hole/light-hole mixing makes the projected scalar-potential matrix element acquire a pseudospin-dependent overlap phase.
To first order in wave vector, this yields~\cite{Miserev2017a}:

\begin{equation}\label{eq:LA2}
\begin{aligned}
H_U &=\alpha_U(0)\sigma_z\left[\left(\pdv{U}{X}\right)k_Y-\left(\pdv{U}{Y}\right)k_X\right], \\
\lambda_{\text{el}} &=\alpha_U(0)\pdv{U}{X}=-e\alpha_U(0)E_X^{\text{stat}}.
\end{aligned}
\end{equation}

The second line applies to a potential gradient along $X$.
Here $\alpha_U(0)$ is the long-wavelength confinement coefficient, with units of length squared, $e>0$ is the elementary charge, and $E_X^{\text{stat}}$ is the static in-plane electric field.
The potential-energy gradient therefore determines the direction and strength of this electrostatic SOI.

For our 11 nm Ge well, the symmetric hard-wall estimate gives $\Delta_{\text{LH}}=118\ \mathrm{meV}$ and $\alpha_U(0)=0.325\ \mathrm{nm}^2$.
Using the Ge parameters in Ref.~\cite{Abadillo-Uriel2023a}, the coefficient multiplying $\pdv*{\epsilon_{Xz}}{z}$ in Eq.~\eqref{eq:LA1} is $38.55\ \mathrm{eV}\,\mathrm{nm}^2$; this channel contributes $1\ \mathrm{meV}\,\mathrm{nm}$ for a local shear gradient of $2.59\times10^{-5}\ \mathrm{nm}^{-1}$.
The strain and electrostatic terms add locally, and their noncancelling spatial contribution is represented by the effective transport coefficient.
We adopt $\lambda=1\ \mathrm{meV}\,\mathrm{nm}$ in the model.

\section{Experimental and theoretical analysis of zero-field transport}
\label{sec:S9}
\subsection{Temperature stability of the second-order nonlinear response at zero magnetic field}
\label{subsec:S9A}

\begin{figure}[htbp]
{\raggedright\large\bfseries SM Figure~\ref*{fig:S14}\par}
\centering
\includegraphics[width=\columnwidth]{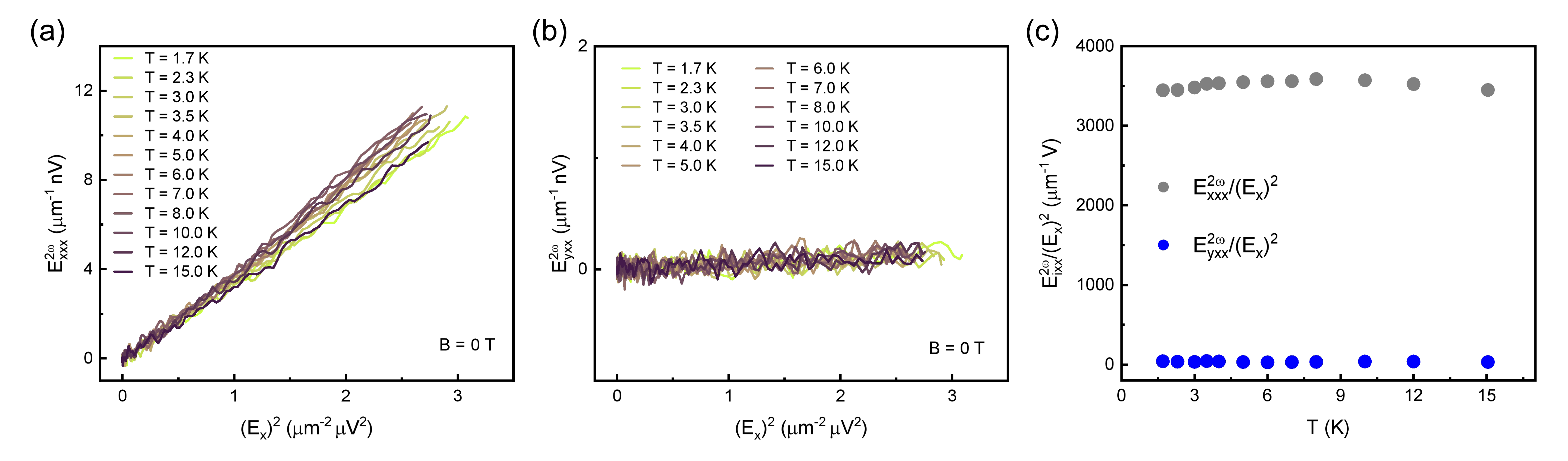}
\caption{Temperature dependence of second-order nonlinear transport at $B = 0\ \mathrm{T}$.
(a--b) $E_{xxx}^{2\omega}$ and $E_{yxx}^{2\omega}$ plotted against the square of the linear longitudinal electric field $(E_x)^2$ for temperatures ranging from 1.7 K to 15 K.
(c) Second-order nonlinear coefficients $E_{xxx}^{2\omega}/(E_x)^2$ (gray) and $E_{yxx}^{2\omega}/(E_x)^2$ (blue) extracted from linear fits to panels (a--b) as a function of temperature.}
\label{fig:S14}
\end{figure}

Our mechanism analysis focuses on the zero-magnetic-field limit, where time-reversal symmetry (TRS) is intact and imposes stringent constraints on the second-order nonlinear conductivity tensor $\chi_{ijk}$.
Figure~\ref{fig:S14}(a) plots $E_{xxx}^{2\omega}$ against $(E_x)^2$ across a temperature range from 1.7 K to 15 K.
For each temperature, $E_{xxx}^{2\omega}$ shows prominent linear dependence on $(E_x)^2$ with no temperature modulation.
$E_{yxx}^{2\omega}$ remains close to zero over the measured ranges of $(E_x)^2$ and temperature [Fig.~\ref{fig:S14}(b)].
Fitting these datasets yields the normalized nonlinear coefficient $E_{ixx}^{2\omega}/(E_x)^2$, whose temperature evolution is summarized in Fig.~\ref{fig:S14}(c).
The longitudinal normalized nonlinear signal (gray circles) persists with only weak temperature modulation, while the transverse component (blue circles) stays close to zero at all measured temperatures.

The normalized longitudinal coefficient $E_{xxx}^{2\omega}/(E_x)^2$ persists with only weak temperature modulation, while the transverse coefficient stays close to zero [Fig.~\ref{fig:S14}(c)].
At $B = 0\ \mathrm{T}$ neither intrinsic band geometry nor the clean finite-frequency response can supply such a dc offset: the preserved symmetries eliminate the intrinsic contributions, and the regular clean response vanishes as $\omega\to 0$ (Sec.~\ref{sec:S9}).
The temperature-stable longitudinal signal is therefore disorder-mediated.
Within a first-Born treatment, a Bloch wavepacket acquires a gauge-invariant coordinate shift upon scattering between spin-split eigenstates; the associated side-jump velocity, together with the field-induced virtual interband modification of the scattering amplitudes, yields a second-order current that survives the quasistatic limit ($\omega\tau_{\text{t}}\ll 1$) and inherits only weak temperature dependence.
The full quantum-kinetic derivation is given in Sec.~\ref{sec:S6}.

Symmetry analysis provides a rigorous explanation for the vanishing $E_{yxx}^{2\omega}$ at zero magnetic field.
Under the preserved mirror symmetry $M_y$, which denotes reflection across the y mirror plane, $E_x^2$ is invariant and the transverse current changes sign, enforcing $\chi_{yxx}=0$ and hence $E_{yxx}^{2\omega}=0$.
The longitudinal current is invariant under $M_y$, so a finite $E_{xxx}^{2\omega}$ is symmetry-allowed.

\subsection{Model and response convention}
\label{subsec:S9B}
We use fixed crystal axes $X\parallel[100]$ and $Y\parallel[010]$, with $z$ normal to the quantum well.
For a hole of charge $+e$, the kinetic momentum is $\pi=-\mathrm{i}\hbar\nabla-eA$, where $\nabla\times A=B\hat{z}$.
The Hamiltonian is:

\begin{equation}\label{eq:S8}
\begin{aligned}
H_0 &=\frac{\pi_X^2+\pi_Y^2}{2m^*}+\frac{\mathrm{i}\alpha_3}{\hbar^3}(\pi_-^3\sigma_+-\pi_+^3\sigma_-)+\frac{\lambda}{\hbar}\pi_Y\sigma_z \\
&+\frac{g_z\mu_{\text{B}}B_z}{2}\sigma_z+V_{\text{dis}}(r), H_E(t)=-eE(t)\cdot r.
\end{aligned}
\end{equation}
Here $r=(X,Y)$, $\hbar$ is the reduced Planck constant, $m^*$ is the hole effective mass, $g_z$ is the effective out-of-plane $g$ factor, $B_z$ is the out-of-plane magnetic field (denoted $B$ elsewhere in this Supplemental Material), and $\mu_{\text{B}}$ is the Bohr magneton.
The Pauli matrices are $\sigma_X,\sigma_Y,\sigma_z$, with $\pi_\pm=\pi_X\pm i\pi_Y$ and $\sigma_\pm=(\sigma_X\pm i\sigma_Y)/2$.
The coefficients $\alpha_3$ and $\lambda$ describe cubic Rashba spin-orbit interaction (RSOI) and the uniform out-of-plane spin-orbit term, respectively.
The cubic coefficient $\alpha_3$ used throughout this Supplemental Material is the dominant $k_+^3$-type cubic term denoted $\alpha_2$ in Eq.~(3) of the main text ($190\ \mathrm{meV}\,\mathrm{nm}^3$, up to an overall sign convention for the cubic term); the linear Rashba term $\alpha_1$ and the subleading $\{k^2,k_+\}$-type cubic term (denoted $\alpha_3$ in the main text) are neglected in the supplemental analysis.

The scalar disorder potential is a sum of radial Thomas-Fermi (TF) impurity potentials $u_{\text{TF}}$, with the mean removed:

\begin{equation}\label{eq:S9}
\begin{aligned}
V_{\text{dis}}(r) &=\sum_j u_{\text{TF}}(\left\vert r-R_j \right\vert)-{\langle \sum_j u_{\text{TF}}(\left\vert r-R_j \right\vert) \rangle}_{\text{dis}}, \\
P(N_S=N) &=\frac{(n_iS)^N}{N!}\mathrm{e}^{-n_i S}.
\end{aligned}
\end{equation}
The positions $R_j$ follow a homogeneous Poisson process of impurity density $n_i$; $N_S$ counts impurities in area $S$, and $\langle\cdot\rangle_{\text{dis}}$ denotes configuration averaging.
This ensemble preserves spatial rotations and reflections.
All disorder-dependent coefficients below denote the bulk, configuration-averaged response at fixed sheet hole density $p$.

For the angular frequency $\omega$, we define positive-frequency amplitudes by:

\begin{equation}\label{eq:S10}
\begin{aligned}
E_a(t) &=E_{a,\omega}\mathrm{e}^{-\mathrm{i}\omega t}+E_{a,\omega}^*\mathrm{e}^{\mathrm{i}\omega t}, \\
j_a^{(2)}(2\omega) &=\sum_{b,c=X,Y} \chi_{abc}(2\omega;\omega,\omega)E_{b,\omega}E_{c,\omega}.
\end{aligned}
\end{equation}
Here $a,b,c\in{X,Y}$, $j_a$ is the sheet current density, and the asterisk denotes complex conjugation.
Thus $\chi_{XXX}$ and $\chi_{YXX}$ are defined with $E_{Y,\omega}=0$.
For $E_X(t)=E_0\cos(\omega t)$, where $E_0$ is the drive peak amplitude, the complex second-order current peak amplitude is $\chi_{aXX}E_0^2/2$.
The lower-case indices used in the measurements refer to device axes; they coincide with $X,Y$ for a $[100]$ Hall bar.

\subsection{Quasistatic quantum metric and Berry curvature contributions}
\label{subsec:S9C}
At $B=0$, time reversal makes the band-energy-normalized quantum metric even in momentum and its derivative odd.
The integral over time-reversed states therefore gives $\chi_{abc}^{\text{QMD}}=-\chi_{abc}^{\text{QMD}}=0$ for the quasistatic quantum metric dipole (QMD) transport term~\cite{Wang2023a,Gao2023a,Das2023a}.
This statement leaves finite-frequency interband polarization to be evaluated explicitly.

For $V_{\text{dis}}=0$ and $B=0$, write the spin-dependent part as $d_k\cdot\sigma$, where $k=(k_X,k_Y)$, $k^2=k_X^2+k_Y^2$, and:

\begin{equation}\label{eq:S11}
\begin{aligned}
d_k &=(\alpha_3k_Y(3k_X^2-k_Y^2),-\alpha_3k_X(k_X^2-3k_Y^2),\lambda k_Y), \\
E_\pm(k) &=\frac{\hbar^2k^2}{2m^*}\pm\Delta_k, \Delta_k=\left\vert d_k \right\vert=\sqrt{\alpha_3^2k^6+\lambda^2k_Y^2}.
\end{aligned}
\end{equation}
The quantity $\Delta_k$ is half the band splitting.
With equilibrium Fermi occupations $f_s=f_0(E_s)$ for $s=\pm$, the Berry curvature $\Omega_{s,z}$ and the Berry-curvature dipole (BCD) component $D_X$ are:

\begin{equation}\label{eq:S12}
\Omega_{\pm,z}(k)=\mp\frac{3\alpha_3^2\lambda k_Yk^4}{\Delta_k^3}, D_X=\sum_{s=\pm} \int f_s \pdv{\Omega_{s,z}}{k_X}\,\frac{\dd[2]{k}}{(2\pi)^2}=0.
\end{equation}
We use the Berry connection $\mathrm{i}\braket{u_s}{\nabla_k u_s}$, where $\ket{u_s}$ is the band eigenstate.
The mirror $M_Y:(X,Y)\mapsto(X,-Y)$ makes the integrand for $D_X$ odd in $k_Y$.
Hence $\chi_{YXX}^{\text{BCD}}=0$ for the $[100]$ drive.
The BCD current is transverse to the electric field~\cite{Sodemann2015a,Du2021b,Wang2025a}, so $\chi_{XXX}^{\text{BCD}}=0$ as well.
Time reversal alone allows a BCD, and $D_Y$ can remain finite for other drive orientations.

\subsection{Clean finite-frequency response}
\label{subsec:S9D}
The clean response follows from the spin equation $\dot{s}=(2/\hbar)d_{k+\kappa(t)}\times s$, where $s$ is the occupation-weighted spin expectation and $\hbar\dot{\kappa}=eE$.
For an $X$-directed drive, $\kappa_\omega=\mathrm{i}eE_{X,\omega}/(\hbar\omega)$.
Expand $s=s_0+\kappa_\omega s_1\mathrm{e}^{-\mathrm{i}\omega t}+\kappa_\omega^2s_2\mathrm{e}^{-2\mathrm{i}\omega t}+\cdots$, with $s_0=(f_+-f_-)d_k/\Delta_k$.
Primes denote $k_X$ derivatives of $d_k$.
The two perturbative orders obey:

\begin{equation}\label{eq:S13}
\begin{aligned}
-\mathrm{i}\omega s_1-\frac{2}{\hbar}d_k\times s_1 &=\frac{2}{\hbar}d_k'\times s_0, \\
-2\mathrm{i}\omega s_2-\frac{2}{\hbar}d_k\times s_2 &=\frac{2}{\hbar}d_k'\times s_1+\frac{1}{\hbar}d_k''\times s_0.
\end{aligned}
\end{equation}
Including the field dependence of the velocity gives:

\begin{equation}\label{eq:S14}
j_X^{(2)}(2\omega)=\frac{e\kappa_\omega^2}{\hbar}\int (d_k'\cdot s_2+d_k''\cdot s_1+\frac{1}{2}d_k'''\cdot s_0)\,\frac{\dd[2]{k}}{(2\pi)^2}.
\end{equation}
Using $d_k\cdot(d_k'\times d_k'')=-18\alpha_3^2\lambda k_Y^2k^2$ and pairing $k_X$ with $-k_X$ yields:

\begin{equation}\label{eq:S15}
\chi_{XXX}^{\text{clean}}=27\mathrm{i}e^3\alpha_3^2\lambda\omega\int \frac{(f_--f_+)k_Y^2k^2}{\Delta_k(4\Delta_k^2-\hbar^2\omega^2)(\Delta_k^2-\hbar^2\omega^2)}\,\frac{\dd[2]{k}}{(2\pi)^2}.
\end{equation}
The retarded prescription is $\omega\mapsto\omega+\mathrm{i}0^+$, and the mirror gives $\chi_{YXX}^{\text{clean}}=0$.
The longitudinal term is generically finite when both spin-orbit interactions are present and the two branches have different occupations.
For an occupied-state difference separated from the band-touching point and interband resonances, its regular low-frequency expansion is:

\begin{equation}\label{eq:S16}
\chi_{XXX}^{\text{clean}}=\frac{27\mathrm{i}e^3\alpha_3^2\lambda\omega}{4}\int \frac{(f_--f_+)k_Y^2k^2}{\Delta_k^5}\,\frac{\dd[2]{k}}{(2\pi)^2}+O(\omega^3).
\end{equation}
This regular contribution vanishes as $\omega \to 0$.
If the band-touching region contributes thermally, the full frequency-dependent expression is required.
A clean continuum at $B=0$ has no momentum relaxation to establish a dissipative dc steady state.
In the experimental quasistatic regime established in \ref{sec:S4}, impurity-mediated terms provide an allowed longitudinal transport channel, while the mirror continues to enforce $\chi_{YXX}(B=0)=0$.

\section{Symmetry-resolved angular dependence of the second-order response}
\label{sec:S10}
The conductivity analysis connects to voltage detection through the second-order resistivity.
Let $\sigma_{ab}(\omega)$ be the linear sheet conductivity, defined by $j_a(\omega)=\sum_b \sigma_{ab}(\omega)E_b(\omega)$.
Inverting the response gives:

\begin{equation}\label{eq:S31}
\rho_{ijk}^{(2)}(2\omega;\omega,\omega)=-\sum_{a,b,c=X,Y} [\sigma^{-1}(2\omega)]_{ia} \chi_{abc}(2\omega;\omega,\omega) [\sigma^{-1}(\omega)]_{bj}[\sigma^{-1}(\omega)]_{ck}.
\end{equation}
This relation includes Hall mixing at finite $B$.
In the quasistatic regime, its zero-frequency value is the tensor used below, with the second-order factor included when converting to measured peak voltages.

The angular dependence probes how the directional spin texture enters nonlinear transport through the current drive and voltage detection.
In the single-mirror model introduced above, $\lambda k_Y\sigma_z$ couples motion along $[010]$ to the out-of-plane pseudospin, where $\lambda$ is the coupling strength, $k_Y$ is the $[010]$ wave vector component, and $\sigma_z$ is the corresponding pseudospin matrix.
For current along $[100]$, the preserved mirror reverses the perpendicular magnetic field $B$ while leaving the longitudinal current and voltage directions unchanged.
It therefore enforces an even longitudinal response and an odd transverse response.
For a $[110]$ drive, the same mirror maps the current onto $[1\bar{1}0]$, allowing both field parities in the longitudinal voltage.
The rotated current also contains components along both crystal axes, bringing mixed nonlinear responses into the measurement.

To connect this structure to the measured voltages, we use fixed crystallographic coordinates $X\parallel[100]$ and $Y\parallel[010]$ and define the quasistatic second-order resistivity by:

\begin{equation}\label{eq:S32}
E_i^{(2)}(t)=\sum_{j,k=X,Y} \rho_{ijk}^{(2)}(B)j_j(t)j_k(t), \rho_{ijk}^{(2)}=\rho_{ikj}^{(2)},
\end{equation}
where $E_i^{(2)}$ is the second-order electric field and $j_j$ is the two-dimensional current density.
For the $[110]$ device, the longitudinal and transverse axes are $x\parallel[110]$ and $y\parallel[\bar{1}10]$.
With an applied current $I(t)=I_\omega\cos(\omega t)$, where $I_\omega$ is the peak amplitude and $\omega$ the angular frequency, tensor rotation gives the signed second-order peak voltages:

\begin{equation}\label{eq:S33}
V_{xxx,\text{e}}^{2\omega,[110]}=\frac{LI_\omega^2}{4\sqrt{2}W^2}(\rho_{XXX,\text{e}}^{(2)}+\rho_{XYY,\text{e}}^{(2)}+2\rho_{YXY,\text{e}}^{(2)}),
\end{equation}
\begin{equation}\label{eq:S34}
V_{xxx,\text{o}}^{2\omega,[110]}=\frac{LI_\omega^2}{4\sqrt{2}W^2}(\rho_{YXX,\text{o}}^{(2)}+2\rho_{XXY,\text{o}}^{(2)}+\rho_{YYY,\text{o}}^{(2)}),
\end{equation}
\begin{equation}\label{eq:S35}
V_{yxx,\text{o}}^{2\omega,[110]}=\frac{I_\omega^2}{4\sqrt{2}W}(\rho_{YXX,\text{o}}^{(2)}-2\rho_{XXY,\text{o}}^{(2)}+\rho_{YYY,\text{o}}^{(2)}).
\end{equation}
Here, $L$ and $W$ are the longitudinal probe separation and channel width.
The subscripts $e$ and $o$ denote half the sum and half the difference, respectively, of a voltage or tensor component evaluated at $B$ and $-B$.
The tensor parities follow from the preserved mirror, and the factor $1/2$ associated with the second-order response is included explicitly.

These expressions connect the even and odd longitudinal responses along $[110]$ to different $[100]$ measurements.
The even combination contains $\rho_{XXX,\text{e}}^{(2)}$, selected by the $[100]$ longitudinal configuration, while the odd combination contains $\rho_{YXX,\text{o}}^{(2)}$, selected by the $[100]$ transverse configuration.
The remaining terms arise from the $[010]$ current component and mixed driving along both axes.
At zero field, the odd coefficients vanish, while the allowed even coefficients support the disorder-mediated nonlinear background discussed above.
At finite field, Zeeman splitting and Landau quantization modify the occupation and spin-dependent scattering weights entering the coefficients.
Within the finite-field skew-scattering picture, their different field dependences determine the competition between the even and odd longitudinal combinations.

Figure~2(a) of the main text resolves this competition.
At $|B|\lesssim1\ \mathrm{T}$, the symmetrized longitudinal voltage forms a broad negative background, reaching approximately $-0.3$ to $-0.4\ \mu\mathrm{V}$ at $|B|\approx0.5$--$0.8\ \mathrm{T}$.
Its even parity connects it to the $[100]$ longitudinal response, while $\rho_{XYY,\text{e}}^{(2)}+2\rho_{YXY,\text{e}}^{(2)}$ permits a different field profile under the rotated drive.
The odd contribution becomes prominent in the marked oscillatory peak pairs.
Near $B=-1.8\ \mathrm{T}$, the voltage reaches approximately $+0.9\ \mu\mathrm{V}$, compared with approximately $-1.0\ \mu\mathrm{V}$ near $B=+1.8\ \mathrm{T}$.
These values identify an odd contribution of order $1\ \mu\mathrm{V}$ with a much smaller even contribution at this pair.
The unequal magnitudes of the neighboring extrema near $|B|\approx1.45\ \mathrm{T}$ show that an even contribution persists within the oscillatory regime.
The observed evolution therefore reflects a change in the relative strengths of the two allowed responses within the same mirror-symmetry setting.

The longitudinal--transverse contrast provides a quantitative constraint on the mixed coefficient.
The term $2\rho_{XXY,\text{o}}^{(2)}$ enters the two odd responses with opposite signs, whereas $\rho_{YXX,\text{o}}^{(2)}+\rho_{YYY,\text{o}}^{(2)}$ enters both with the same sign.
Cancellation in the longitudinal combination can therefore accompany reinforcement in the transverse combination.
In particular, setting $\rho_{XXY,\text{o}}^{(2)}=0$ gives:

\begin{equation}\label{eq:S36}
V_{xxx,\text{o}}^{2\omega,[110]}(B)=\frac{L}{W}V_{yxx,\text{o}}^{2\omega,[110]}(B).
\end{equation}
For $L=200\ \mu\mathrm{m}$ and $W=35\ \mu\mathrm{m}$, this predicts a longitudinal odd voltage approximately $5.7$ times the transverse value.
Digitization of Fig.~2 of the main text instead gives a root-mean-square voltage ratio of approximately $0.35$ over $1.2\leq|B|\leq3.5\ \mathrm{T}$.
After accounting for the probe separations, the corresponding odd electric-field ratio is approximately $0.06$.
Within the tensor description, this hierarchy requires $2\rho_{XXY,\text{o}}^{(2)}$ to substantially cancel $\rho_{YXX,\text{o}}^{(2)}+\rho_{YYY,\text{o}}^{(2)}$ in the longitudinal combination and reinforce it in the transverse combination over the analyzed interval.
Thus, the measured amplitude difference establishes a substantial mixed contribution beyond the [100] transverse coefficient alone.

The even sector supplies a complementary constraint.
The $[110]$ transverse even voltage is governed by:

\begin{equation}\label{eq:S37}
V_{yxx,\text{e}}^{2\omega,[110]}=\frac{I_\omega^2}{4\sqrt{2}W}(-\rho_{XXX,\text{e}}^{(2)}-\rho_{XYY,\text{e}}^{(2)}+2\rho_{YXY,\text{e}}^{(2)}).
\end{equation}
The same coefficients therefore enter the longitudinal and transverse backgrounds through different sums and differences.
The resolved longitudinal background in Fig.~2(a) of the main text, together with the predominantly odd transverse voltage in Fig.~2(b) of the main text, constrains the transverse even combination to remain comparatively weak.
Taken together, the two $[110]$ voltage configurations identify a weak transverse even combination and substantial cancellation within the longitudinal odd combination.
These constraints expose mixed nonlinear responses that the $[100]$ longitudinal and transverse measurements alone cannot determine.

\clearpage

\clearpage

\clearpage

\clearpage

\clearpage

\clearpage

\clearpage

\clearpage

\clearpage

\clearpage

\clearpage

\clearpage

\clearpage

\clearpage

\clearpage
\renewcommand{\bibsection}{\section*{References}\label{sec:references}}
\bibliographystyle{apsrev4-2}
\bibliography{bibliography}